\pdfoutput=1
\documentclass[aps,pra,reprint,superscriptaddress,amsmath,amssymb,longbibliography,floatfix]{revtex4-2}
\usepackage{graphicx}
\usepackage{bm}
\usepackage{array}
\usepackage{placeins}
\usepackage{url}
\usepackage{booktabs}
\usepackage[hidelinks]{hyperref}
\hypersetup{pdftitle={Dual-target simultaneous cross-resonance in fixed-frequency transmons},
  pdfauthor={Nilton F. G. Filho et al.}}

\newcounter{calibrationalgorithm}
\newsavebox{\calibrationalgorithmbox}

\usepackage{latexml}
\iflatexml\fi
\begin{document}
\title{Dual-target simultaneous cross-resonance in fixed-frequency transmons}
\author{Nilton~F.~G.~Filho}
\email{u305017k@ecs.osaka-u.ac.jp}
\affiliation{Graduate School of Engineering Science, The University of Osaka, Toyonaka, Osaka 560-8531, Japan}
\affiliation{Center for Quantum Information and Quantum Biology, The University of Osaka, Toyonaka, Osaka 560-8531, Japan}
\author{Kazuhisa~Ogawa}
\email{k-ogawa.qiqb@osaka-u.ac.jp}
\affiliation{Center for Quantum Information and Quantum Biology, The University of Osaka, Toyonaka, Osaka 560-8531, Japan}
\affiliation{Graduate School of Information Science and Technology, The University of Osaka, Suita, Osaka 565-0871, Japan}
\author{Toshi~Sumida}
\affiliation{QuEL, Inc., Hachioji, Tokyo 192-0082, Japan}
\author{Ryutaro~Ohira}
\affiliation{QuEL, Inc., Hachioji, Tokyo 192-0082, Japan}
\author{Koichiro~Ban}
\affiliation{Graduate School of Information Science and Technology, The University of Osaka, Suita, Osaka 565-0871, Japan}
\author{Akinori~Machino}
\affiliation{Graduate School of Engineering Science, The University of Osaka, Toyonaka, Osaka 560-8531, Japan}
\affiliation{Center for Quantum Information and Quantum Biology, The University of Osaka, Toyonaka, Osaka 560-8531, Japan}
\author{Yuto~Ikegai}
\affiliation{Center for Quantum Information and Quantum Biology, The University of Osaka, Toyonaka, Osaka 560-8531, Japan}
\author{Takafumi~Miyanaga}
\affiliation{Center for Quantum Information and Quantum Biology, The University of Osaka, Toyonaka, Osaka 560-8531, Japan}
\author{Hidehisa~Shiomi}
\affiliation{Center for Quantum Information and Quantum Biology, The University of Osaka, Toyonaka, Osaka 560-8531, Japan}
\affiliation{QuEL, Inc., Hachioji, Tokyo 192-0082, Japan}
\author{Yasunari~Suzuki}
\affiliation{RIKEN Center for Quantum Computing, Wako, Saitama 351-0198, Japan}
\affiliation{Center for Quantum Information and Quantum Biology, The University of Osaka, Toyonaka, Osaka 560-8531, Japan}
\author{Yutaka~Tabuchi}
\affiliation{RIKEN Center for Quantum Computing, Wako, Saitama 351-0198, Japan}
\affiliation{Center for Quantum Information and Quantum Biology, The University of Osaka, Toyonaka, Osaka 560-8531, Japan}
\author{Shuhei~Tamate}
\affiliation{RIKEN Center for Quantum Computing, Wako, Saitama 351-0198, Japan}
\author{Makoto~Negoro}
\email{negoro.makoto.qiqb@osaka-u.ac.jp}
\affiliation{Center for Quantum Information and Quantum Biology, The University of Osaka, Toyonaka, Osaka 560-8531, Japan}
\affiliation{Graduate School of Information Science and Technology, The University of Osaka, Suita, Osaka 565-0871, Japan}
\begin{abstract}
\medmuskip=4mu plus 2mu minus 2mu\relax\looseness=-1 %
Multiqubit operations on fixed-frequency transmons are often built from sequential CNOT gates driven by cross-resonance (CR), whose long durations accumulate decoherence errors. Although simultaneous drives can shorten them, driving two target qubits from one control qubit at their distinct frequencies has not been benchmarked as a calibrated gate. Here, we implement dual-target simultaneous CR (DT-SCR), which realizes a CNOTNOT gate natively in half the duration of two sequential CNOT gates at comparable CR amplitudes per target. We evaluate both gates by the same quantum process tomography procedure, obtaining average gate fidelities of $96.43\%\pm0.41\%$ for DT-SCR and $94.39\%\pm0.52\%$ for sequential CNOT. The equally low coherent errors of both gates indicate that the fidelity gain comes from the shorter duration, which roughly halves the decoherence error. Using error amplification, we measure an unconditional mixed-target $XX$ rotation of about $2$~mrad per DT-SCR gate, as predicted by the effective Hamiltonian we derive. For sequential CNOT, the rotation is too small to distinguish from zero. Finally, in a seven-qubit cluster-state preparation circuit, DT-SCR halves the entangling depth and raises the state fidelity from $72.6\%\pm0.4\%$ to $83.6\%\pm0.4\%$.
\end{abstract}
\maketitle
\section{\label{sec:introduction}Introduction}
\iflatexml\else\begin{figure*}[t]
\centering
\includegraphics[clip,width=\textwidth]{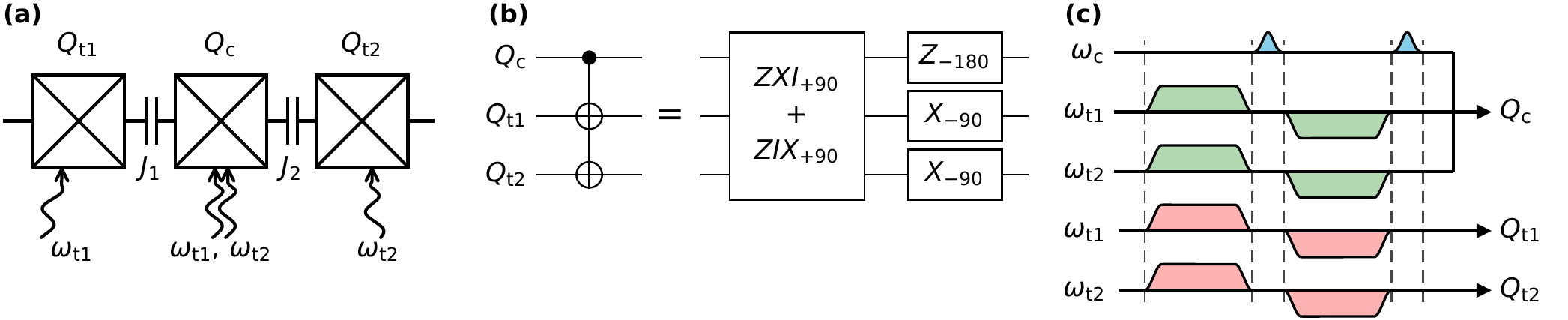}
\caption{\label{fig:pulse_overview}Device geometry, CNOTNOT construction, and DT-SCR pulse schedule. (a) Shared-control three-transmon geometry. (b) Construction of the CNOTNOT operation from the conditional $\pi/2$ rotations $ZXI$ and $ZIX$ (each a $ZX90$) and local single-qubit corrections; rotation subscripts in the diagram are in degrees. (c) DT-SCR implementation, in which the two conditional rotations are driven simultaneously, with CR tones on the control qubit (green), target cancellation and rotary tones (red), and $\pi$ pulses (blue).}
\end{figure*}
\fi

Fixed-frequency transmon processors provide a scalable platform for quantum computing based on
microwave control and readout~\cite{kjaergaard2020superconducting,blais2021circuitqed,koch2007chargeinsensitive,krantz2019guide}. With fixed couplings, these processors need no flux control, which reduces their sensitivity to flux noise and avoids the additional control line that each tunable element requires~\cite{krantz2019guide}. This simplicity makes the architecture amenable to larger numbers of qubits~\cite{chow2011simple}. The most widely used
entangling gate in this architecture is the cross-resonance (CR) gate~\cite{paraoanu2006microwave,rigetti2010fully,chow2011simple,magesan2020effective,kandala2021demonstration,tripathi2019operation}, in which a microwave drive
on a control qubit at the frequency of a coupled target qubit rotates the target conditionally on the state of the control. Because this conditional rotation is much slower than a resonant single-qubit rotation, CR gates are relatively long~\cite{krantz2019guide}. On these processors, a controlled-NOT (CNOT) gate is usually constructed from a CR gate and single-qubit rotations~\cite{krantz2019guide,chow2011simple}, so multiqubit operations built from several sequential CNOT gates accumulate decoherence errors.

These sequences can be shortened by hardware-aware decompositions~\cite{bowman2023hardware,earnest2021pulse,gokhale2020openpulse} or by native multiqubit operations that drive several CR interactions simultaneously. The simplest such operations act on a chain of three coupled qubits. The roles of these qubits follow from the processor layout, which often assigns the control and target roles in an alternating pattern on the lattice to avoid frequency collisions, near-resonances between qubit transitions that degrade CR gates~\cite{hertzberg2021laser,inoue2026collision}. The middle qubit of the chain is then either a target shared by two controls or a control coupled to two targets. Simultaneous drives on such shared targets and controls could entangle longer chains in fewer layers and thus reduce the error accumulated from decoherence in circuits such as cluster-state preparation~\cite{briegel2001persistent,raussendorf2001oneway}, syndrome extraction~\cite{takita2016weight,chamberland2020topological}, and Hamiltonian simulation of spin models~\cite{kim2023utility}.

For a shared target, previous studies have realized iToffoli and parity gates with simultaneous CR drives from the two controls~\cite{kim2022itoffoli,itoko2024parity}. A variant that additionally uses a three-body interaction has been proposed numerically~\cite{xu2026multiqubit}. For a shared control, we call driving the control simultaneously at the distinct frequencies of its two targets dual-target simultaneous cross-resonance (DT-SCR). A proof-of-concept fan-out experiment demonstrated DT-SCR by comparing output populations with those of sequential CNOT gates~\cite{gokhale2020fanout}. With numerically optimized pulses, DT-SCR has shown high coherent fidelities in simulation, and an effective Hamiltonian has been derived for two targets at a common frequency driven by a single CR tone~\cite{wang2026allmicrowave}. When the target frequencies differ, however, the two CR tones act through the same anharmonic control qubit and can induce additional interactions. It remains unclear whether, in a calibrated DT-SCR gate on hardware, the reduction in decoherence error from the shorter duration exceeds the error that these interactions add.

In this work, we show that DT-SCR achieves a higher gate fidelity than sequential CNOT gates driven at comparable CR amplitudes per target. At the coherence times of our device, the errors that the second tone adds are small compared with the reduction in decoherence error from the shorter duration. We first derive the effective Hamiltonian to identify the interactions added by the second tone. We then consider the CNOTNOT gate, which applies a CNOT from the shared control to each target. We implement it with DT-SCR and, for comparison, with two CNOT gates applied sequentially, which we call sequential CNOT. For both implementations, we choose the operating durations from simulations that also predict their fidelities, and we develop a calibration procedure for DT-SCR. Next, we characterize both implementations experimentally. On the tested device, their coherent errors agree within the measurement uncertainties, and with error amplification we resolve the predicted unconditional mixed-target $XX$ rotation, which acts on both targets independently of the control state. Finally, we apply DT-SCR to a seven-qubit cluster-state preparation circuit, where it yields a higher state fidelity than sequential CNOT.

\section{\label{sec:theory}\label{sec:framework}Effective Hamiltonian}
We derive the effective Hamiltonian of DT-SCR and identify how the second tone changes the conditional interactions and which mixed-target interactions it adds.

\iflatexml\par
\begin{figure*}[t]
\centering
\includegraphics[clip,width=\textwidth]{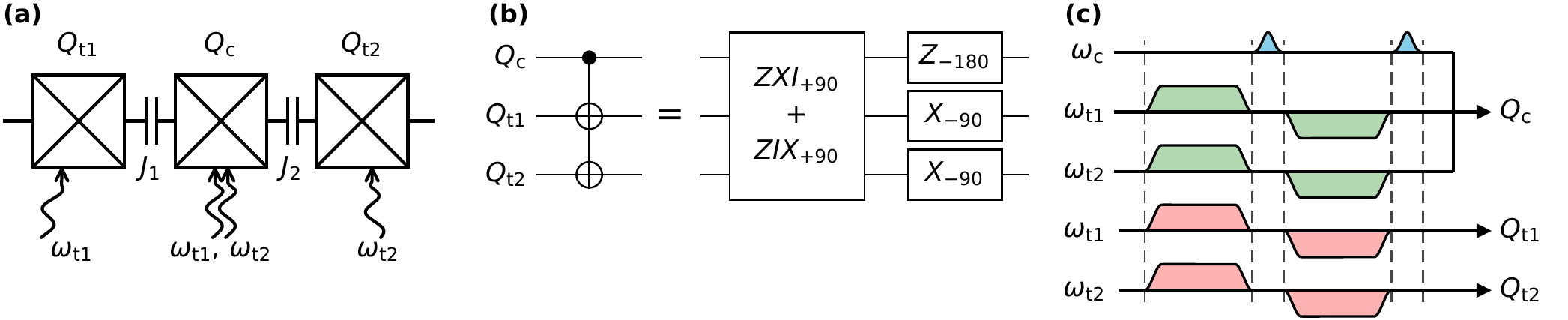}
\caption{\label{fig:pulse_overview}Device geometry, CNOTNOT construction, and DT-SCR pulse schedule. (a) Shared-control three-transmon geometry. (b) Construction of the CNOTNOT operation from the conditional $\pi/2$ rotations $ZXI$ and $ZIX$ (each a $ZX90$) and local single-qubit corrections; rotation subscripts in the diagram are in degrees. (c) DT-SCR implementation, in which the two conditional rotations are driven simultaneously, with CR tones on the control qubit (green), target cancellation and rotary tones (red), and $\pi$ pulses (blue).}
\end{figure*}
\fi
In DT-SCR, one control qubit $Q_{\mathrm{c}}$ is coupled to two target qubits $Q_{\mathrm{t}1}$ and $Q_{\mathrm{t}2}$, as shown in Fig.~\ref{fig:pulse_overview}(a). We model the three transmons as Duffing oscillators~\cite{koch2007chargeinsensitive,blais2021circuitqed} and drive the control at the two target frequencies,
\begin{equation}
\begin{aligned}
\frac{H}{\hbar}={}&\sum_{q\in\{\mathrm{c},\mathrm{t}1,\mathrm{t}2\}}\left(\omega_qa_q^\dagger a_q+\frac{\alpha_q}{2}a_q^{\dagger2}a_q^2\right)\\
&+\sum_{i=1}^{2}J_i\left(a_{\mathrm{c}}^\dagger a_{\mathrm{t}i}+a_{\mathrm{t}i}^\dagger a_{\mathrm{c}}\right)\\
&+\sum_{i=1}^{2}\frac{\Omega_i}{2}\left(e^{-i(\omega_{\mathrm{t}i}t+\phi_i)}a_{\mathrm{c}}^\dagger+e^{i(\omega_{\mathrm{t}i}t+\phi_i)}a_{\mathrm{c}}\right),
\end{aligned}
\label{eq:main_model_hamiltonian}
\end{equation}
where $\omega_q$, $\alpha_q$, and $a_q$ are the frequency, anharmonicity, and annihilation operator of qubit $q$, tone~$i$ has drive strength $\Omega_i$ and phase $\phi_i$, and control--target pair~$i$ has coupling $J_i$ and detuning $\Delta_i=\omega_{\mathrm{c}}-\omega_{\mathrm{t}i}$, all as angular frequencies. Pauli strings are ordered as $(\mathrm{c},\mathrm{t}1,\mathrm{t}2)$. We express the effective Hamiltonian in angular-frequency units,
\begin{equation}
\frac{H_{\mathrm{eff}}}{\hbar}=\frac12\sum_{P\ne III}\nu_P P,
\label{eq:pauli_convention}
\end{equation}
where the sum runs over the three-qubit Pauli strings $P$ other than $III$, and $\nu_P$ is the angular rotation rate of $P$. A constant term rotates by $\theta_P=\nu_Pt$ in a time $t$. Error angles of a finite gate are defined in the same way from $U_{\mathrm{ideal}}^\dagger U$, where $U$ is the implemented gate and $U_{\mathrm{ideal}}$ the ideal one.

For a single CR tone, moving to the frame of the drive removes the time dependence, and a Schrieffer--Wolff (SW) transformation then gives a static effective Hamiltonian. With two tones at distinct frequencies, no rotating frame makes both tones static, and the Hamiltonian remains periodic in time at the beat of the two tones. We therefore work with the Floquet Hamiltonian in Sambe space, where it is time independent, and derive the effective Hamiltonian with a two-stage SW transformation after the rotating-wave approximation~\cite{sambe1973steady,bukov2016periodicsw,schrieffer1966canonical,bravyi2011schrieffer} (Appendix~\ref{app:hamiltonian}). The expansion keeps terms through fourth order in the normalized drives $\Omega_i/|\Delta_i|$, which includes all the two-tone terms discussed below, and the closed forms are leading order in $J_i/|\Delta_i|$. A superscript $(n)$ on a rate or Hamiltonian marks a term of order $n$ in the drives.

We call a flat-top pulse with zero CR phases and no drives on the targets the CR-only case. In this case, the rates of the conditional terms $ZXI$ and $ZIX$ appear at first order and take the single-tone CR form~\cite{magesan2020effective,malekakhlagh2020firstprinciples}
\begin{equation}
\begin{aligned}
\nu_{ZXI}^{(1)}&=-\frac{J_1\Omega_1\alpha_{\mathrm{c}}}{\Delta_1(\Delta_1+\alpha_{\mathrm{c}})},\\
\nu_{ZIX}^{(1)}&=-\frac{J_2\Omega_2\alpha_{\mathrm{c}}}{\Delta_2(\Delta_2+\alpha_{\mathrm{c}})}.
\end{aligned}
\label{eq:main_zxi_coefficient}
\end{equation}
Each tone is applied with an echo, two CR pulses of opposite sign separated by control $\pi$ pulses~\cite{corcoles2013process,sheldon2016procedure}, as shown in Fig.~\ref{fig:pulse_overview}(c). We denote by an overline the leading echo average, the average of the Hamiltonian over the echo sequence. In this average, the unconditional $IX$ terms and the static $ZZ$ terms cancel, and to first order in the drives the Hamiltonian becomes
\begin{equation}
\frac{\overline H_{\mathrm{echo}}^{(1)}}{\hbar}=\frac12\left(\nu_{ZXI}^{(1)}ZXI+\nu_{ZIX}^{(1)}ZIX\right).
\label{eq:main_leading_echo}
\end{equation}
Conditional angles of $\pi/2$, each a $ZX90$, together with the local corrections in Fig.~\ref{fig:pulse_overview}(b), implement CNOTNOT. Each rate depends only on its own tone, and $ZXI$ and $ZIX$ commute; at this order, simultaneous and sequential driving give identical evolutions for equal angles.

Two-tone contributions appear at higher order. At second order, terms proportional to $\Omega_1\Omega_2$ generate $IXX$ and $ZXX$, which vanish when either tone is absent. At third order, terms proportional to $\Omega_i|\Omega_j|^2$ with $j\neq i$ modify $\nu_{ZXI}$ and $\nu_{ZIX}$. When both targets lie above the control ($\Delta_1<0$, $\Delta_2<0$), these corrections have the opposite sign to the first-order rates, so each tone weakens the $ZX$ interaction of the other target (Appendix~\ref{app:hamiltonian}). We characterize mixed-target rotations by the set
\begin{equation}
\mathcal M=\{I,Z\}\otimes\{X,Y\}\otimes\{X,Y\}
\label{eq:main_mixed_sector_set}
\end{equation}
of the eight transverse two-target operators with the control in $I$ or $Z$; $IXX$ is an unconditional mixed-target interaction mediated by the control. Only these control operators appear because the SW transformation separates the two control states. Terms that flip the control are off-resonant, so adiabatic pulse ramps keep their effect small. In the CR-only case, $IXX$ and $ZXX$ are the only nonzero components of $\mathcal M$.

In the leading echo average, $ZXX$ cancels because it changes sign under the control $\pi$ pulse and is even under reversal of both CR tones, whereas $IXX$ is even under both operations and survives. The echoed Hamiltonian is therefore that of Eq.~(\ref{eq:main_leading_echo}), with the third-order corrections to $\nu_{ZXI}$ and $\nu_{ZIX}$ and an additional term $\nu_{IXX}^{(2)}IXX/2$. With $\Delta_\Sigma\equiv\Delta_1+\Delta_2$, the $IXX$ rate is
\begin{equation}
\nu_{IXX}^{(2)}=\frac{J_1J_2\Omega_1\Omega_2\alpha_{\mathrm{c}}\Delta_\Sigma(\Delta_\Sigma+2\alpha_{\mathrm{c}})}{(\Delta_1+\alpha_{\mathrm{c}})^2(\Delta_2+\alpha_{\mathrm{c}})^2(\Delta_\Sigma+\alpha_{\mathrm{c}})(\Delta_\Sigma+3\alpha_{\mathrm{c}})}.
\label{eq:main_ixx_coefficient}
\end{equation}
Appendix~\ref{app:hamiltonian} compares this expression with the exact Floquet coefficient. Finite pulses, nonzero phases, and drives on the targets can generate all eight terms of $\mathcal M$, leave a residual $ZXX$ after the echo, and modify the other interactions. The complete-gate simulations of Sec.~\ref{subsec:comparison} include these effects and the terms that flip the control.%

\section{\label{sec:experiment}\label{sec:implementation}Gate Implementation and Calibration}
\subsection{\label{subsec:device}Device and gates}
To test whether DT-SCR outperforms the conventional sequential CNOT, we compare the two as implementations of a CNOTNOT gate. We use a three-qubit subset, or triplet, of a 144-qubit square-lattice processor of fixed-frequency transmons designed and fabricated at RIKEN~\cite{tamate2022packaging,spring2025readout}. The triplet comprises one shared control $Q_{\mathrm{c}}$ and two targets $Q_{\mathrm{t}1}$ and $Q_{\mathrm{t}2}$, whose measured parameters are listed in Table~\ref{tab:device}. The processor is controlled with a multichannel qubit controller (QuEL-1 SE, QuEL, Inc.)~\cite{kurimoto2026quel1se} and the Qubex control software~\cite{machino2026qube,qubexgithub}. Appendix~\ref{app:experimental_methods} describes the control and readout setup.
\begin{table}[t]
\caption{\label{tab:device}Measured parameters of the representative triplet. $\zeta_i$ is the static $ZZ$ frequency shift between $Q_{\mathrm{c}}$ and $Q_{\mathrm{t}i}$, and $T_2$ is the Hahn-echo coherence time.}
\centering
\footnotesize
\renewcommand{\arraystretch}{1.15}
\setlength{\tabcolsep}{6pt}
\begin{tabular}{@{}lrrr@{}}
\toprule
Parameter & \multicolumn{1}{c}{$Q_{\mathrm{c}}$} & \multicolumn{1}{c}{$Q_{\mathrm{t}1}$} & \multicolumn{1}{c}{$Q_{\mathrm{t}2}$} \\
\midrule
$\omega/2\pi$ (GHz) & 4.148 & 4.793 & 4.726 \\
$\alpha/2\pi$ (MHz) & $-197$ & $-283$ & $-268$ \\
$J_i/2\pi$ (MHz)    & \multicolumn{1}{c}{--} & 6.25 & 5.91 \\
$\zeta_i/2\pi$ (kHz) & \multicolumn{1}{c}{--} & 123 & 135 \\
$T_1$ ($\mu$s)       & 71.6  & 37.0  & 68.1 \\
$T_2$ ($\mu$s)       & 41.2  & 47.9  & 59.1 \\
\bottomrule
\end{tabular}
\end{table}

Both gates use the same pulse elements and CR pulses of equal duration. DT-SCR applies the two CR tones simultaneously and therefore takes half the time of sequential CNOT. Both start from the same CR amplitudes, which we raise by a few percent in the DT-SCR calibration to compensate the weakening of the $ZX$ rates derived in Sec.~\ref{sec:theory}. The pulse elements are echoed CR pulses with 16-ns raised-cosine ramps, derivative removal by adiabatic gate (DRAG) control $\pi$ pulses~\cite{motzoi2009simple}, and cancellation and rotary tones on the targets, as shown for DT-SCR in Fig.~\ref{fig:pulse_overview}(c). On each target, we use a cancellation tone to cancel the unconditional rotation~\cite{sheldon2016procedure} and a rotary tone to suppress the error terms that do not commute with the drive on that target~\cite{sundaresan2020reducing}. We set the rotary amplitude to the first rotary condition derived for a single CR drive, the smallest amplitude at which the residual rotation of the target about $Y$ vanishes. Under simultaneous driving, this choice suppresses coherent errors while keeping the mixed-target rotations small (Appendix~\ref{app:target_drives}). In sequential CNOT, we apply dynamical decoupling (DD)~\cite{viola1999dynamical} $\pi$ pulses to the idle target during each CNOT gate to refocus its quasi-static frequency shifts.

\subsection{\label{subsec:comparison}\label{sec:numerics}Gate durations}
We choose the DT-SCR duration from Lindblad simulations of both gates, which give the average gate fidelity as a function of total duration (Fig.~\ref{fig:fidelity_comparison} and Appendix~\ref{app:numerical}). Shorter gates accumulate less decoherence error but need stronger CR drives, especially at large control--target detunings (Eq.~(\ref{eq:main_zxi_coefficient})). The simulated fidelity of DT-SCR peaks at 384~ns without any amplitude limit. Because the two CR tones of DT-SCR share the output channel of the control qubit, each tone can use only about half of the full-scale output of the controller (Appendix~\ref{app:experimental_methods}). We therefore use 512~ns, the shortest simulated duration within this limit. Sequential CNOT, with the same CR pulses, lasts 1024~ns, although each of its CNOT gates could use the full output. Running both gates at comparable CR amplitudes per target emulates a setup in which a diplexer, a frequency combiner, merges one output channel per tone without loss, so that DT-SCR could also use the full output. Optimized separately within the full-scale output, sequential CNOT is best at a total duration of 640~ns, where its simulated fidelity of $97.07\%$ is still below the $97.80\%$ of DT-SCR at 512~ns (Table~\ref{tab:gate_summary}).
\iflatexml\par
\begin{figure}[t]
\centering
\includegraphics[clip,width=\columnwidth]{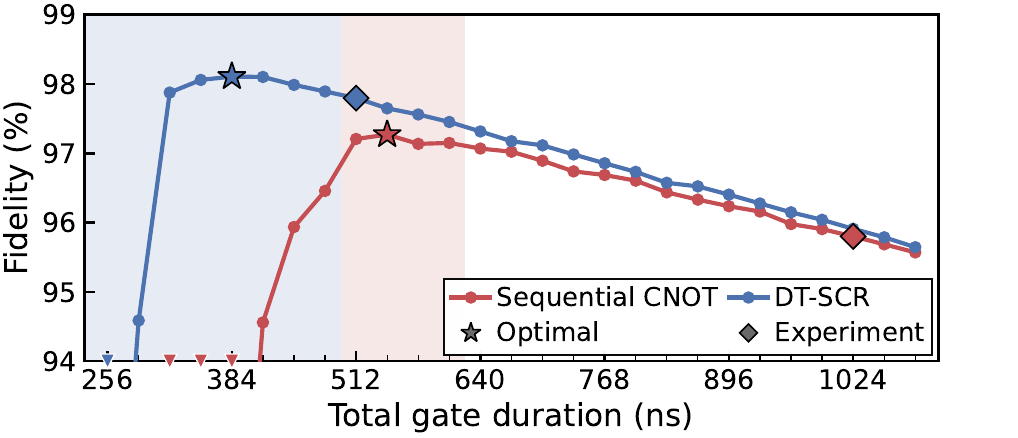}
\caption{\label{fig:fidelity_comparison}Simulated average gate fidelity of CNOTNOT versus total duration. Stars mark the optimal durations without the full-scale limit. Diamonds show simulated fidelities at the experimental durations. Triangles mark points below the plotted range. Shading marks durations at which the required drive exceeds the controller full-scale limit for DT-SCR (blue) and sequential CNOT (red).}
\end{figure}
\fi

\subsection{\label{subsec:calibration_procedure}DT-SCR calibration}
\iflatexml\else\begin{figure}[t]
\centering
\includegraphics[clip,width=\columnwidth]{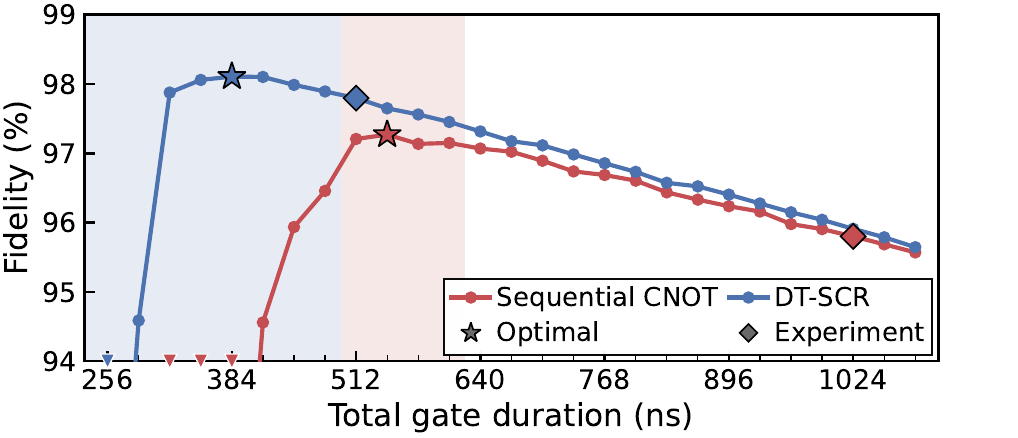}
\caption{\label{fig:fidelity_comparison}Simulated average gate fidelity of CNOTNOT versus total duration. Stars mark the optimal durations without the full-scale limit. Diamonds show simulated fidelities at the experimental durations. Triangles mark points below the plotted range. Shading marks durations at which the required drive exceeds the controller full-scale limit for DT-SCR (blue) and sequential CNOT (red).}
\end{figure}
\fi
We calibrate DT-SCR at its fixed duration (Appendix~\ref{app:calibration}), starting from the calibration of each control--target pair alone, which we also use for sequential CNOT. For each pair, we set the CR phase and the cancellation tone from CR Hamiltonian tomography~\cite{sheldon2016procedure} and then scan the CR amplitude to reach $ZX90$. For DT-SCR, we measure the Hamiltonian rates of both targets during the simultaneous drive with the same tomography. From these rates, we compute four errors, namely the unconditional rotation of each target, the phase of each conditional rotation (set by its $ZY$ component), the imbalance of the two conditional rates, and the rotation of each target about $Z$, which tilts the axis of its conditional rotation. We first correct the $Z$ rotation by adjusting the drive frequency of each target, the common frequency of its CR, cancellation, and rotary tones. We then reduce the other three errors by iteratively updating the CR phases, the CR amplitudes, and the cancellation tones. Because we start from the pair calibrations, we correct only the changes caused by simultaneous driving.

For the 512-ns DT-SCR gate, all four errors are below $18$~kHz after 11 iterations. The CR amplitudes are then $5.7\%$ larger on average than in the pair calibrations and agree with those of the simulated 512-ns gate within about $2\%$ (Appendix~\ref{app:calibration}).

\section{\label{sec:results}Gate Characterization and Application}
\subsection{\label{subsec:gate_evaluation}Gate fidelity}
\iflatexml\else\begin{figure*}[t]
\centering
\includegraphics[clip,width=\textwidth]{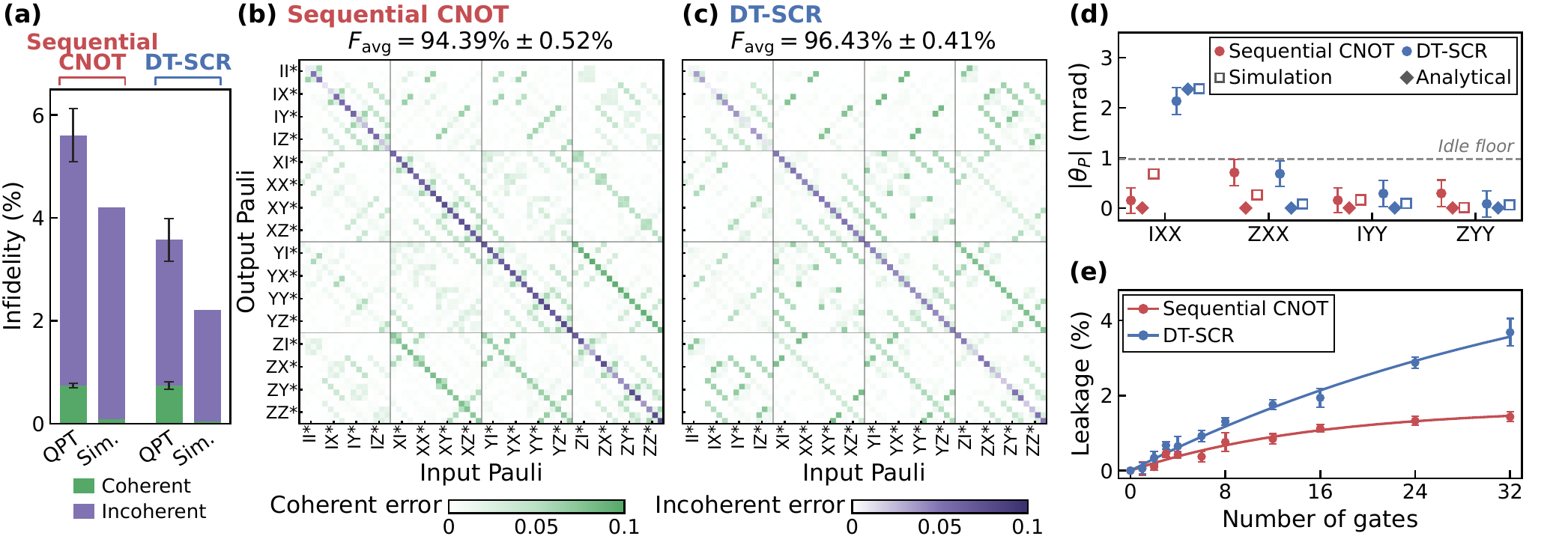}
\caption{\label{fig:gate_evaluation}Experimental characterization of CNOTNOT. (a) Measured and simulated average gate infidelity, split into coherent and incoherent parts. Error bars give the standard deviation over five repeats of the total and of the coherent infidelity. (b) Sequential CNOT and (c) DT-SCR deviations $|R_{\mathrm{err}}-I|$ of the error PTMs from the identity, reconstructed from the pooled data of five repeats, with the diagonal elements (purple), which mainly reflect incoherent errors, and the off-diagonal elements (green), which mainly reflect coherent errors, on the same scale. The fidelities above the matrices give the mean and standard deviation over five separate reconstructions. The asterisk denotes the four Pauli operators on the third qubit. (d) Magnitudes of the $XX/YY$ MEADD angles per gate from experiment, with bootstrap error bars, simulation, and analytical values, and the idle floor (dashed line). (e) Control-qubit leakage population above a duration-matched idle versus the number of gates, with leakage--seepage fits (lines).}
\end{figure*}
\fi

We first characterize both gates with quantum process tomography (QPT)~\cite{chuang1997blackbox}, including output virtual-$Z$ corrections, single-qubit $Z$ rotations after the gate that we fit to the data (Appendix~\ref{app:qpt}), and compare the results with simulation in Fig.~\ref{fig:gate_evaluation} and Table~\ref{tab:gate_summary}. The measured average gate fidelity is $96.43\%\pm0.41\%$ for DT-SCR and $94.39\%\pm0.52\%$ for sequential CNOT, a gain of $2.0\%$ that agrees with the simulated gain. Both measured fidelities lie $1.4\%$ below simulation, an offset that includes the state preparation and measurement (SPAM) errors of the tomography.
\iflatexml\par
\begin{figure*}[t]
\centering
\includegraphics[clip,width=\textwidth]{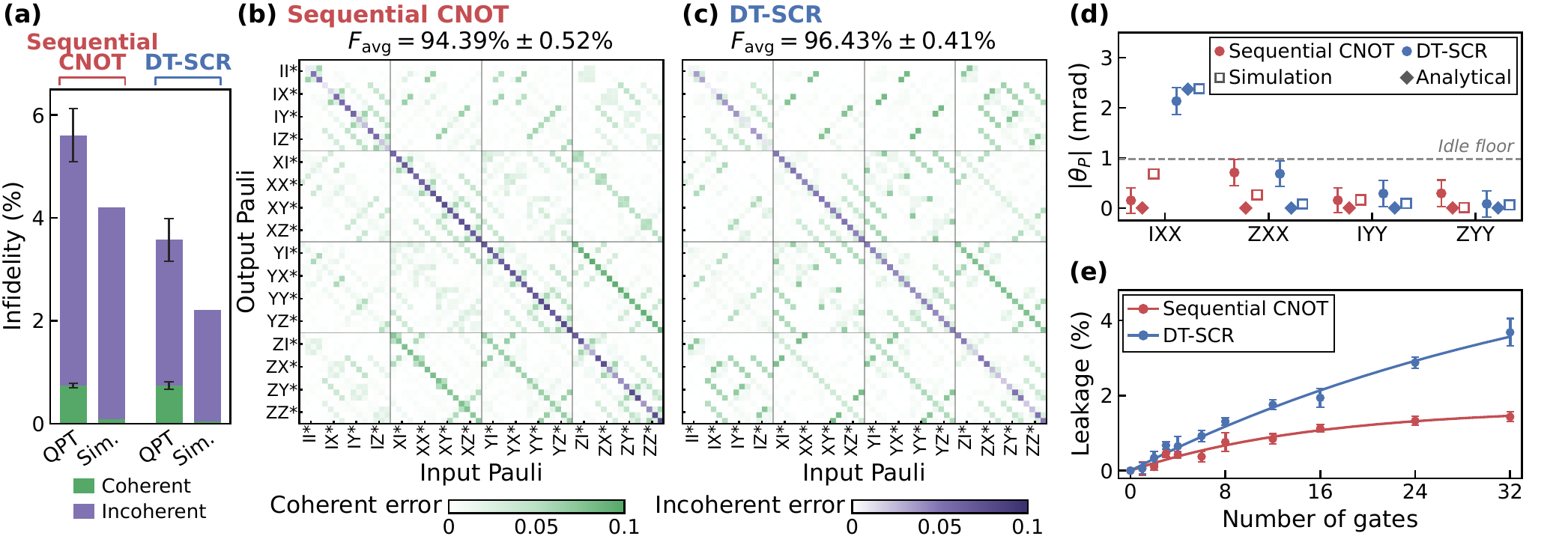}
\caption{\label{fig:gate_evaluation}Experimental characterization of CNOTNOT. (a) Measured and simulated average gate infidelity, split into coherent and incoherent parts. Error bars give the standard deviation over five repeats of the total and of the coherent infidelity. (b) Sequential CNOT and (c) DT-SCR deviations $|R_{\mathrm{err}}-I|$ of the error PTMs from the identity, reconstructed from the pooled data of five repeats, with the diagonal elements (purple), which mainly reflect incoherent errors, and the off-diagonal elements (green), which mainly reflect coherent errors, on the same scale. The fidelities above the matrices give the mean and standard deviation over five separate reconstructions. The asterisk denotes the four Pauli operators on the third qubit. (d) Magnitudes of the $XX/YY$ MEADD angles per gate from experiment, with bootstrap error bars, simulation, and analytical values, and the idle floor (dashed line). (e) Control-qubit leakage population above a duration-matched idle versus the number of gates, with leakage--seepage fits (lines).}
\end{figure*}
\fi
\begin{table}[t]
\caption{\label{tab:gate_summary}Simulated and measured characteristics of DT-SCR and sequential CNOT on the triplet of Table~\ref{tab:device}. Uncertainties are standard deviations over the five QPT repeats and bootstrap standard deviations for the MEADD and leakage fits; leakage rows report control-qubit leakage.}
\centering
\footnotesize
\renewcommand{\arraystretch}{1.15}
\setlength{\tabcolsep}{2.0pt}
\begin{tabular}{@{}l r@{\,$\pm$\,}l r@{\,$\pm$\,}l@{}}
\toprule
Quantity & \multicolumn{2}{c}{DT-SCR} & \multicolumn{2}{c}{Sequential CNOT} \\
\midrule
Gate duration (ns)                 & \multicolumn{2}{c}{512}   & \multicolumn{2}{c}{1024} \\
Simulated fidelity (\%)            & \multicolumn{2}{c}{97.80} & \multicolumn{2}{c}{95.80} \\
Measured fidelity, QPT (\%)        & 96.43 & 0.41              & 94.39 & 0.52 \\
Coherent infidelity, QPT (\%)      & 0.74  & 0.07              & 0.74  & 0.05 \\
$IXX$ angle per gate (mrad)        & $-2.13$ & 0.26            & 0.15  & 0.26 \\
Fitted leakage rate (\%/gate)      & 0.162 & 0.009             & 0.108 & 0.011 \\
Simulated leakage (\%/gate)        & \multicolumn{2}{c}{0.084} & \multicolumn{2}{c}{0.071} \\
\bottomrule
\end{tabular}
\end{table}

To find where this gain comes from, we split the infidelity into coherent and incoherent parts, because the interactions added by the second tone cause coherent errors, whereas decoherence causes incoherent errors. We extract the coherent part of the infidelity from the Hamiltonian components of the error generator~\cite{blumekohout2022taxonomy}, defined as the logarithm of the error Pauli transfer matrix (PTM) $R_{\mathrm{err}}=R_{\mathrm{exp}}R_{\mathrm{ideal}}^{-1}$ relative to the ideal CNOTNOT operation. Figure~\ref{fig:gate_evaluation}(a) shows both parts, and Figs.~\ref{fig:gate_evaluation}(b) and \ref{fig:gate_evaluation}(c) show the deviation $|R_{\mathrm{err}}-I|$ of the error PTMs from the identity. The coherent part is $0.74\%\pm0.07\%$ for DT-SCR and $0.74\%\pm0.05\%$ for sequential CNOT, so within the QPT uncertainties we find no increase in coherent error from simultaneous driving. The off-diagonal elements of the error PTMs, which come mainly from single-qubit rotations, have similar magnitudes in both gates. The mixed-target contributions to the average gate infidelity sum to less than $0.01\%$ for both gates.

The fidelity gain therefore lies in the incoherent part, which falls from $4.87\%\pm0.51\%$ for sequential CNOT to $2.83\%\pm0.40\%$ for DT-SCR, and all 63 nonidentity diagonal deviations are smaller for DT-SCR. In the simulation, the incoherent part is $4.12\%$ for sequential CNOT and $2.16\%$ for DT-SCR, with coherent parts of $0.08\%$ and $0.04\%$. The simulated incoherent part comes only from qubit relaxation and dephasing at the measured coherence times of Table~\ref{tab:device}, so it grows with the gate duration. The simulated reduction in the incoherent part is consistent with the measured gain and indicates that the shorter duration roughly halves the decoherence error.

\iflatexml\else\begin{figure*}[t]
\centering
\includegraphics[clip,width=\textwidth]{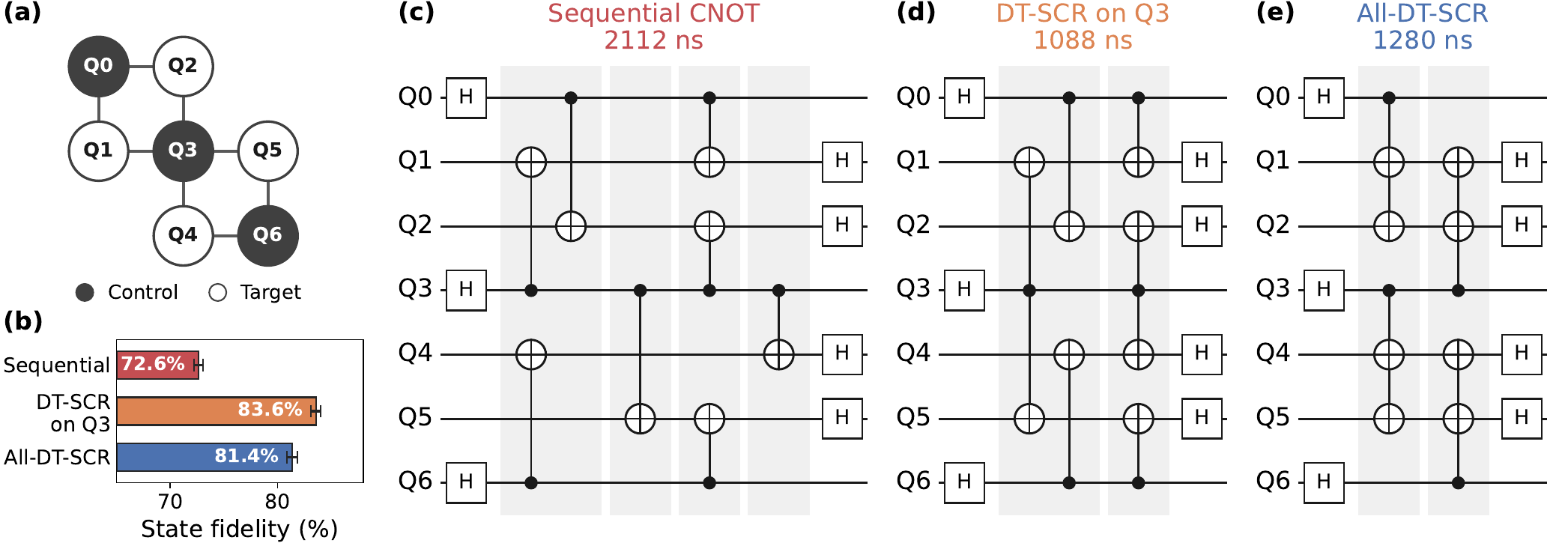}
\caption{\label{fig:cluster_state}Seven-qubit cluster-state preparation. (a) Device subgraph with qubits Q0--Q6 and control--target assignment. (b) Measured state fidelity for the three implementations; error bars are standard errors over the eight acquisition rounds. Circuits with local Hadamard rotations are shown for (c) sequential CNOT, (d) DT-SCR on Q3 with CNOT gates elsewhere, and (e) all-DT-SCR.}
\end{figure*}
\fi

\subsection{\label{subsec:mixed_leakage}Mixed-target rotations and leakage}
QPT of a single gate cannot isolate two errors that simultaneous driving can add or increase, mixed-target rotations and leakage, so we measure them with repeated gates. The mixed-target rotations derived in Sec.~\ref{sec:theory} are too small to resolve by QPT (Sec.~\ref{subsec:gate_evaluation}), but their angles accumulate over repeated gates. We measure the mixed-target angles with Matrix-Element Amplification using Dynamical Decoupling (MEADD)~\cite{gross2024meadd}, an error-amplification method that we adapt to three-qubit gates (Appendix~\ref{app:meadd}). Figure~\ref{fig:gate_evaluation}(d) compares the measured angles of $IXX$, $ZXX$, $IYY$, and $ZYY$ with numerical simulation, with the analytical values of the effective Hamiltonian, and with the measured idle floor of $0.97$~mrad, the largest angle fitted from duration-matched idle sequences without gates. For DT-SCR, we measure $\theta_{IXX}=-2.13\pm0.26$~mrad per gate, compared with $-2.38$~mrad per gate from the simulation (Appendix~\ref{app:target_drives}) and $-2.4$~mrad from Eq.~(\ref{eq:main_ixx_coefficient}) at the drive matching the experimental conditional rate. For sequential CNOT, we measure $+0.15\pm0.26$~mrad, compared with $-0.68$~mrad from the simulation, in which the complete pulse sequence produces a small coherent $IXX$ term (Sec.~\ref{sec:theory}). Both values lie below the idle floor, as do the other three terms. The measured $IXX$ rotation of DT-SCR alone contributes an infidelity of about $10^{-6}$ per gate.

QPT also does not separate leakage out of the computational subspace from other incoherent errors. We track the leaked population with three-level readout after repeated gates (Appendix~\ref{app:leakage_measurement}). After 32 gates, the probability of finding at least one qubit in $|2\rangle$ exceeds that after a duration-matched idle by $4.0\%\pm0.4\%$ for DT-SCR and $2.0\%\pm0.2\%$ for sequential CNOT. Most of this population is on the control qubit. Fitting a model of leakage and of seepage back into the computational subspace~\cite{wood2018leakage} to the control population, shown in Fig.~\ref{fig:gate_evaluation}(e), we obtain a leakage rate of $0.162\%\pm0.009\%$ per gate for DT-SCR and $0.108\%\pm0.011\%$ for sequential CNOT (Table~\ref{tab:gate_summary}). The seepage rates per unit time agree between the two gates. The simulated control leakage per gate is $0.084\%$ for DT-SCR and $0.071\%$ for sequential CNOT (Appendix~\ref{app:numerical}) and arises mostly from pure dephasing during the drive. The simulation therefore accounts for neither the measured rates nor their difference. Simultaneous driving also allows two-tone leakage transitions, which take one photon from each tone. The frequencies of this triplet avoid the collisions that make these transitions resonant (Appendix~\ref{app:collision_maps}), so the measured leakage does not stem from them.

\subsection{\label{subsec:cluster_state}Cluster-state preparation}
To test whether the gate-level advantage carries over to a multiqubit circuit, we prepare a seven-qubit cluster state~\cite{briegel2001persistent} on the square-lattice subgraph of Fig.~\ref{fig:cluster_state}(a). Its preparation needs several entangling layers during which idle qubits decohere, so halving the entangling depth reduces the decoherence error more here than in a three-qubit circuit. The sequential CNOT circuit in Fig.~\ref{fig:cluster_state}(c) has four entangling layers and lasts 2112~ns. The circuit in Fig.~\ref{fig:cluster_state}(d) replaces the four CNOT gates of the central control Q3 with two DT-SCR gates and keeps CNOT gates elsewhere, so two entangling layers suffice. All entangling gates in this circuit last 512~ns, and the circuit lasts 1088~ns. The all-DT-SCR circuit of Fig.~\ref{fig:cluster_state}(e) uses DT-SCR for every entangling gate. On the outer controls Q0 and Q6, DT-SCR needs $608$~ns to stay within the full-scale output. We run every DT-SCR gate of this circuit at $608$~ns, so the circuit lasts $1280$~ns.
\iflatexml\par
\begin{figure*}[t]
\centering
\includegraphics[clip,width=\textwidth]{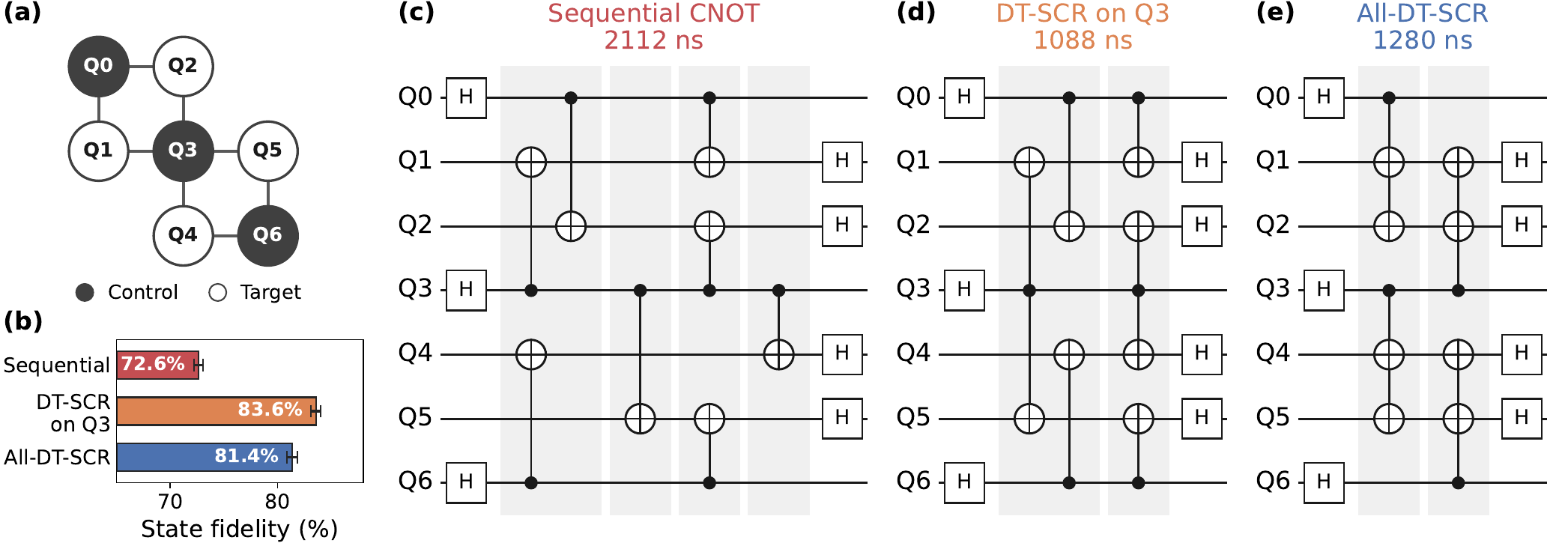}
\caption{\label{fig:cluster_state}Seven-qubit cluster-state preparation. (a) Device subgraph with qubits Q0--Q6 and control--target assignment. (b) Measured state fidelity for the three implementations; error bars are standard errors over the eight acquisition rounds. Circuits with local Hadamard rotations are shown for (c) sequential CNOT, (d) DT-SCR on Q3 with CNOT gates elsewhere, and (e) all-DT-SCR.}
\end{figure*}
\fi

We calibrate the DT-SCR gates of the circuits in Figs.~\ref{fig:cluster_state}(d) and \ref{fig:cluster_state}(e) on six triplets as in Sec.~\ref{subsec:calibration_procedure} and characterize them by QPT as in Sec.~\ref{subsec:gate_evaluation} (Appendix~\ref{app:cluster}). For each gate, the coherent part of the QPT infidelity is $0.4$--$0.6\%$. In all circuits, we apply DD to idle qubits. The state fidelity is the mean expectation value of the 128 elements of the stabilizer group of the ideal state, and we measure all 127 nonidentity elements with readout-error mitigation. A fidelity above $50\%$, the largest that a biseparable state can reach, certifies genuine seven-qubit entanglement~\cite{toth2005detecting}.

As shown in Fig.~\ref{fig:cluster_state}(b), halving the entangling depth with DT-SCR raises the state fidelity from $72.6\%\pm0.4\%$ for the sequential CNOT circuit to $83.6\%\pm0.4\%$ for the circuit with DT-SCR on Q3. The all-DT-SCR circuit, whose DT-SCR gates all run at the longer duration that the outer controls need, reaches $81.4\%\pm0.5\%$, so the advantage over the sequential CNOT circuit persists. With an error budget based on the benchmarked gate errors and coherence times (Appendix~\ref{app:cluster}), we attribute most of the predicted gain to reduced idle time. The measured gain is larger because the remainder of the infidelity, which the budget does not explain, grows with the number of entangling layers.

\section{\label{sec:discussion_conclusion}\label{sec:discussion}Discussion and Conclusion}
We have derived the effective Hamiltonian of the two-tone CR drive in closed form and used DT-SCR to implement a CNOTNOT gate on fixed-frequency transmons. Each tone weakens the $ZX$ interaction of the other target, and the two tones add an unconditional mixed-target interaction ($IXX$) that survives the echo and requires both CR tones at leading order. On hardware, we compensate the weakening in the calibration by raising the CR amplitudes by a few percent. Using error amplification, we measure an $IXX$ rotation that agrees with the effective Hamiltonian and with the simulation. The coherent errors of both gates agree within the QPT uncertainties, and the measured reduction in incoherent error agrees with the simulated reduction in decoherence error from the shorter duration. We measured the fidelity gain at comparable CR amplitudes per target. Even when sequential CNOT uses the full output at its optimal duration and each tone of DT-SCR only half of it, the simulation still favors DT-SCR (Sec.~\ref{subsec:comparison}). In a seven-qubit cluster-state circuit, halving the entangling depth with DT-SCR raises the state fidelity. From the error budget, we attribute most of the predicted gain to reduced idle time.

DT-SCR can replace two CNOT gates that share a control qubit when the gain from the shorter duration exceeds the additional error from simultaneous driving, the frequency allocation avoids two-tone collisions, and the controller can supply both tones. The first of these conditions depends on the coherence times. With longer coherence times, the reduction in decoherence error from the shorter duration becomes smaller, whereas the infidelity from the $IXX$ rotation, which persists after calibration, does not. We compare these two errors for the 512-ns DT-SCR gate and the 1024-ns sequential CNOT, assuming perfect calibration and scaling all coherence times by the same factor. The $IXX$ rotation then outweighs the reduction in decoherence error only at a control-qubit $T_1$ above about $1.5$~s. This $T_1$ is more than two orders of magnitude longer than the millisecond-scale relaxation times of the best transmon qubits reported so far~\cite{bahrami2026highcoherence}. This estimate does not include the higher measured leakage of DT-SCR, discussed below.

The second condition and the gate duration both depend on chip design. A frequency allocation that avoids two-tone collisions, in addition to the usual CR collisions~\cite{hertzberg2021laser,inoue2026collision} (Appendix~\ref{app:collision_maps}), reduces leakage and the $IXX$ rotation. Placing the targets at detunings of the same magnitude and opposite sign from the control further cancels the leading $IXX$ term in Eq.~(\ref{eq:main_ixx_coefficient}). The mean tone frequency then equals the control frequency and lies half an anharmonicity from the two-tone $0\leftrightarrow2$ condition of Eq.~(\ref{eq:main_control_two_photon}). This allocation therefore trades a smaller $IXX$ rotation for a smaller margin to this collision. Targets in the straddling regime, within one anharmonicity below the control frequency, give a stronger CR interaction and thus a shorter gate at a given drive amplitude. They also give a stronger static $ZZ$ coupling~\cite{malekakhlagh2020firstprinciples}, which multipath couplers can suppress~\cite{kandala2021demonstration}.

The third condition depends on the control electronics. The shorter durations of Fig.~\ref{fig:fidelity_comparison} exceed the output limit of our setup and need one output channel per tone. Such electronics would also allow simultaneous driving of more targets per control without reducing the amplitude of each tone, although each additional tone introduces more potential frequency collisions.

In the simulations, DT-SCR raises the control-qubit leakage by much less than in our experiment. The mechanism of the measured excess leakage on this device therefore remains an open question. Whether this excess leakage grows with drive strength affects how much fidelity we can gain by shortening the gate. Measuring it at several gate durations would show this dependence. At higher fidelities, interleaved randomized benchmarking~\cite{magesan2012irb} or cycle benchmarking~\cite{erhard2019cycle} could characterize CNOTNOT with less sensitivity to SPAM errors than QPT.

Beyond cluster states, DT-SCR can shorten other circuits in which several CNOT gates share a control qubit, such as fan-out and Greenberger--Horne--Zeilinger (GHZ) state preparation~\cite{gokhale2020fanout} and Hamiltonian simulation of spin models~\cite{kim2023utility}. DT-SCR thus offers a way to reduce the decoherence error that sequential CNOT gates accumulate in multiqubit operations on fixed-frequency transmons. Combined with simultaneous drives on shared targets~\cite{kim2022itoffoli,itoko2024parity}, it could also entangle qubit chains in fewer layers than sequential CNOT gates.

\begin{acknowledgments}
This work was supported in part by JST COI-NEXT (Grant No.~JPMJPF2014), JST Moonshot R\&D (Grant
Nos.~JPMJMS256L, JPMJMS256F, and JPMJMS256E), MEXT Q-LEAP (Grant Nos.~JPMXS0118068682 and
JPMXS0120319794), and JST SPRING (Grant No.~JPMJSP2138).
\end{acknowledgments}

\section*{Data Availability}
The curated experimental data, numerical simulation outputs, and analysis code that support the findings of this article are openly available~\cite{zenodo2026dtscr}.

\section*{Conflicts of Interest}
Some authors are affiliated with QuEL, Inc., which commercializes superconducting-qubit
control technology related to the experimental platform used in this work. The authors declare
no other competing interests.

\section*{AI Use Disclosure}
The authors used Claude Code (Anthropic, Claude Opus 5.5), Codex (OpenAI, GPT-6.2 Sol and GPT-6.3 Astra), and Antigravity (Google, Gemini 3.8 Flash and Gemini 4 Neon) to help write simulation and analysis code, check derivations and numerical results, prepare figures, and draft and edit the manuscript. The authors directed this work, checked the analytical results against independent numerical calculations and the reported values against the archived data~\cite{zenodo2026dtscr}, and take full responsibility for the content.

\appendix

\section{\label{app:hamiltonian}\label{app:swpt}\label{app:eff_derivation}Derivation of the Effective Hamiltonian}

\subsection{\label{appsub:model_floquet}Floquet model}
We derive the effective Hamiltonian of Sec.~\ref{sec:theory} for a constant-amplitude CR segment of Eq.~(\ref{eq:main_model_hamiltonian}) with tone phases $\phi_i$. All Hamiltonians are in angular-frequency units, with number operators $n_q=a_q^\dagger a_q$. We use the mean drive frequency as an intermediate rotating frame to keep the static couplings time independent. The Fourier indices chosen in Eq.~(\ref{eq:sambe_projector_app}) reference the control to tone~1 and each target to its respective drive frequency.

In the frame that rotates all transmons at the mean tone frequency $\omega_{\mathrm{f}}=(\omega_{\mathrm{t}1}+\omega_{\mathrm{t}2})/2$, the Hamiltonian is $\mathcal H^{(0)}+\mathcal V(t)$, with the static part
\begin{equation}
\begin{aligned}
\mathcal H^{(0)}={}&\sum_{q}\left[(\omega_q-\omega_{\mathrm{f}})n_q+\frac{\alpha_q}{2}a_q^{\dagger 2}a_q^2\right]\\
&+\sum_{i=1}^{2}J_i\left(a_{\mathrm{c}}^\dagger a_{\mathrm{t}i}+a_{\mathrm{t}i}^\dagger a_{\mathrm{c}}\right)
\end{aligned}
\label{eq:h0_theory}
\end{equation}
and a drive with harmonics $\pm\delta_{\mathrm{b}}$ only, $\delta_{\mathrm{b}}=-\Delta_{12}/2$, where $\Delta_{12}=\omega_{\mathrm{t}1}-\omega_{\mathrm{t}2}$ is the target--target detuning,
\begin{equation}
\begin{aligned}
\mathcal V(t)&=\mathcal H^{(-1)}e^{i\delta_{\mathrm{b}} t}+\mathcal H^{(+1)}e^{-i\delta_{\mathrm{b}} t},\\
\mathcal H^{(-1)}&=\frac{\Omega_1}{2}e^{-i\phi_1}a_{\mathrm{c}}^\dagger+\frac{\Omega_2}{2}e^{+i\phi_2}a_{\mathrm{c}},
\end{aligned}
\label{eq:drive_harmonics_app}
\end{equation}
with $\mathcal H^{(+1)}=[\mathcal H^{(-1)}]^\dagger$.

The Floquet operator $\mathcal H_{\mathrm S}=\mathcal H^{(0)}+\mathcal V(t)-i\partial_t$ has the Sambe-space matrix elements
\begin{equation}
\langle\mu,m|\mathcal H_{\mathrm S}|\mu',m'\rangle=m\delta_{\mathrm{b}}\,\delta_{\mu\mu'}\delta_{mm'}+\langle\mu|\mathcal H^{(m'-m)}|\mu'\rangle,
\label{eq:sambe_matrix_app}
\end{equation}
where $\mu$ and $\mu'$ label transmon product states and $m$ indexes the Fourier functions $e^{im\delta_{\mathrm{b}} t}$. We diagonalize $\mathcal H^{(0)}$ and label its computational dressed states $|\widetilde{\boldsymbol b}\rangle$ by their bare-state overlaps, with $\boldsymbol b=(b_{\mathrm{c}},b_1,b_2)$. The retained Sambe manifold is
\begin{equation}
\mathsf P=\sum_{\boldsymbol b\in\{0,1\}^3}|\widetilde{\boldsymbol b},m_{\mathrm{ref}}(\boldsymbol b)\rangle\langle\widetilde{\boldsymbol b},m_{\mathrm{ref}}(\boldsymbol b)|,
\qquad\mathsf Q=1-\mathsf P,
\label{eq:sambe_projector_app}
\end{equation}
where $m_{\mathrm{ref}}(\boldsymbol b)=b_{\mathrm{c}}+b_1-b_2$ references the control to tone~1 and the targets to their respective tones.

\subsection{\label{appsub:sw_projection}Schrieffer--Wolff expansion}
In the static eigenbasis, the unperturbed quasienergies are
\begin{equation}
E^{(0)}_{\boldsymbol\ell,m}=m\delta_{\mathrm{b}}+\varepsilon_{\boldsymbol\ell},
\label{eq:bare_sambe_energy_app}
\end{equation}
where $\varepsilon_{\boldsymbol\ell}$ are the eigenvalues of $\mathcal H^{(0)}$, with $\boldsymbol\ell$ labeling its eigenstates, and the drive $\mathcal V(t)$ is the perturbation. We write the anti-Hermitian generator as $\mathcal S=\sum_{r=1}^4\mathcal S^{(r)}$ and transform $\mathcal H_{\mathrm S}$ as $e^{\mathcal S}\mathcal H_{\mathrm S}e^{-\mathcal S}$. At drive degree $r$, let $\mathcal R^{(r)}$ be the residual after the lower-order transformations. We choose the off-block anti-Hermitian generator to satisfy
\begin{equation}
\mathcal S_{pq}^{(r)}=\frac{\mathcal R_{pq}^{(r)}}{E_p^{(0)}-E_q^{(0)}},\qquad \mathcal S_{qp}^{(r)}=-\left(\mathcal S_{pq}^{(r)}\right)^*,
\label{eq:sw_recursion_app}
\end{equation}
where $p\in\mathsf P$, $q\in\mathsf Q$, and within-block generator elements are zero. Thus $\mathsf P e^{\mathcal S}\mathcal H_{\mathrm S}e^{-\mathcal S}\mathsf Q$ vanishes through total drive degree four. Products and commutators are truncated consistently at that degree. Virtual transitions still modify the within-block Hamiltonian through the commutators. The drive expansion requires weak mixing across the eliminated blocks. We therefore compare these coefficients with the exact Floquet coefficients below.

Within $\mathsf P$, a second SW transformation separates the four states with control label $0$ from the four with control label $1$, using
\begin{equation}
\mathsf P_{\mathrm{c}}^{(b_{\mathrm{c}})}=\sum_{b_1,b_2=0}^1|\widetilde{b_{\mathrm{c}} b_1b_2},m_{\mathrm{ref}}\rangle\langle\widetilde{b_{\mathrm{c}} b_1b_2},m_{\mathrm{ref}}|,
\quad b_{\mathrm{c}}\in\{0,1\}.
\label{eq:control_sector_projectors_app}
\end{equation}
This stage applies the same recursion between $\mathsf P_{\mathrm{c}}^{(0)}$ and $\mathsf P_{\mathrm{c}}^{(1)}$, using their zeroth-order quasienergy differences and the same cutoff in total drive degree. The resulting $H_{\mathrm{eff}}/\hbar$ is block diagonal in the control label. For the drive expansion, the static dressed basis is aligned within each control sector to the bare computational reference basis using the unitary polar factor of their overlap. The coefficients follow from Pauli orthogonality,
\begin{equation}
\nu_P=\frac14\operatorname{Tr}_{\mathrm{comp}}\!\left[P\frac{H_{\mathrm{eff}}}{\hbar}\right],
\label{eq:pauli_expansion_app}
\end{equation}
where the trace runs over the eight computational labels.

\subsection{\label{appsub:fourth_order}Echo-surviving terms}
At first order in the drive and leading order in the couplings, the conditional coefficients reduce to Eq.~(\ref{eq:main_zxi_coefficient}). The unconditional $IX$ and the exchange-induced $ZZ$ coefficients take their single-tone forms~\cite{magesan2020effective,malekakhlagh2020firstprinciples}. We absorb local $Z$-frame shifts into the frame calibration. In the leading echo average of Eq.~(\ref{eq:main_leading_echo}), let $s_\Omega$ be the sign of a term under reversal of both drive amplitudes and $s_X$ its sign under the control $\pi$ pulse, $X_{\mathrm{c}}PX_{\mathrm{c}}=s_XP$. The term survives when $s_\Omega s_X=+1$,
\begin{equation}
\begin{aligned}
(s_\Omega,s_X)_{ZXI,ZIX}&=(-,-),\\
(s_\Omega,s_X)_{IXX,IYY}&=(+,+),\\
(s_\Omega,s_X)_{ZXX,ZYY}&=(+,-),
\end{aligned}
\label{eq:echo_parities_app}
\end{equation}
so $ZXI$, $ZIX$, $IXX$, and $IYY$ survive, whereas $ZXX$ and $ZYY$ cancel.

For the CR-only drive, the effective Hamiltonian is real, so $IXY$, $IYX$, $ZXY$, and $ZYX$ vanish. In the exact Floquet result, $IYY$ and $ZYY$ are zero within the numerical accuracy, below $0.2\%$ of $IXX$ and $ZXX$ up to $\Omega_i/|\Delta_i|=0.48$. The single-tone terms $ZZX$ and $ZXZ$, in which the conditional rate on one target depends on the state of the other, appear at third order in the couplings, survive the echo like $ZXI$ and $ZIX$, and, for a constant drive at the experimental strength, reach $-2.5$ and $1.9$~mrad per $ZX90$. In sequential CNOT, the DD $\pi$ pulses on the idle target remove them; in the simulated DT-SCR gate, they stay below $0.4$~mrad at the adopted strength of the target drives (Appendix~\ref{app:target_drives}). Besides $IXX$ of Eq.~(\ref{eq:main_ixx_coefficient}), the second-order $ZXX$ coefficient before the echo is, at leading order in the couplings,
\begin{equation}
\begin{aligned}
\nu_{ZXX}^{(2)}={}&\frac{J_1J_2\Omega_1\Omega_2\alpha_{\mathrm{c}}^2\Delta_\Sigma\mathcal F}{\Delta_1^2\Delta_2^2(\Delta_1+\alpha_{\mathrm{c}})^2(\Delta_2+\alpha_{\mathrm{c}})^2}\\
&\times\frac{1}{(\Delta_\Sigma+\alpha_{\mathrm{c}})(\Delta_\Sigma+3\alpha_{\mathrm{c}})},
\end{aligned}
\label{eq:zxx_closed_app}
\end{equation}
where
\begin{equation}
\begin{aligned}
\mathcal F={}&[(\Delta_1+\alpha_{\mathrm{c}})(\Delta_2+\alpha_{\mathrm{c}})]^2+(\Delta_\Sigma+\alpha_{\mathrm{c}})(\Delta_\Sigma+2\alpha_{\mathrm{c}})\\
&\times\bigl[2(\Delta_1+\alpha_{\mathrm{c}})(\Delta_2+\alpha_{\mathrm{c}})-\alpha_{\mathrm{c}}(\Delta_\Sigma+\alpha_{\mathrm{c}})\bigr].
\end{aligned}
\label{eq:nz_appendix}
\end{equation}

\subsection{\label{appsub:device_rates}Comparison with exact Floquet rates}
We use six levels per transmon and replicas $|m|\leq3$ for the drive expansion and $|m|\leq9$ for the finite-drive Floquet comparison, where increasing the cutoff from $|m|\leq8$ changes $IXX$ by $0.08\%$. With the mean rates $\nu_{ZX}=(|\nu_{ZXI}|+|\nu_{ZIX}|)/2$ and $\nu_{IX}$, defined in the same way, at equal normalized drives $\Omega_1/|\Delta_1|=\Omega_2/|\Delta_2|$, Fig.~\ref{fig:appendix_a_drive_coefficients}(a) compares the first order and the expansion up to third order in the drive with the exact Floquet result up to $\Omega_i/|\Delta_i|=0.48$.
\iflatexml\else\begin{figure}[t]
\centering
\includegraphics[clip,width=\columnwidth]{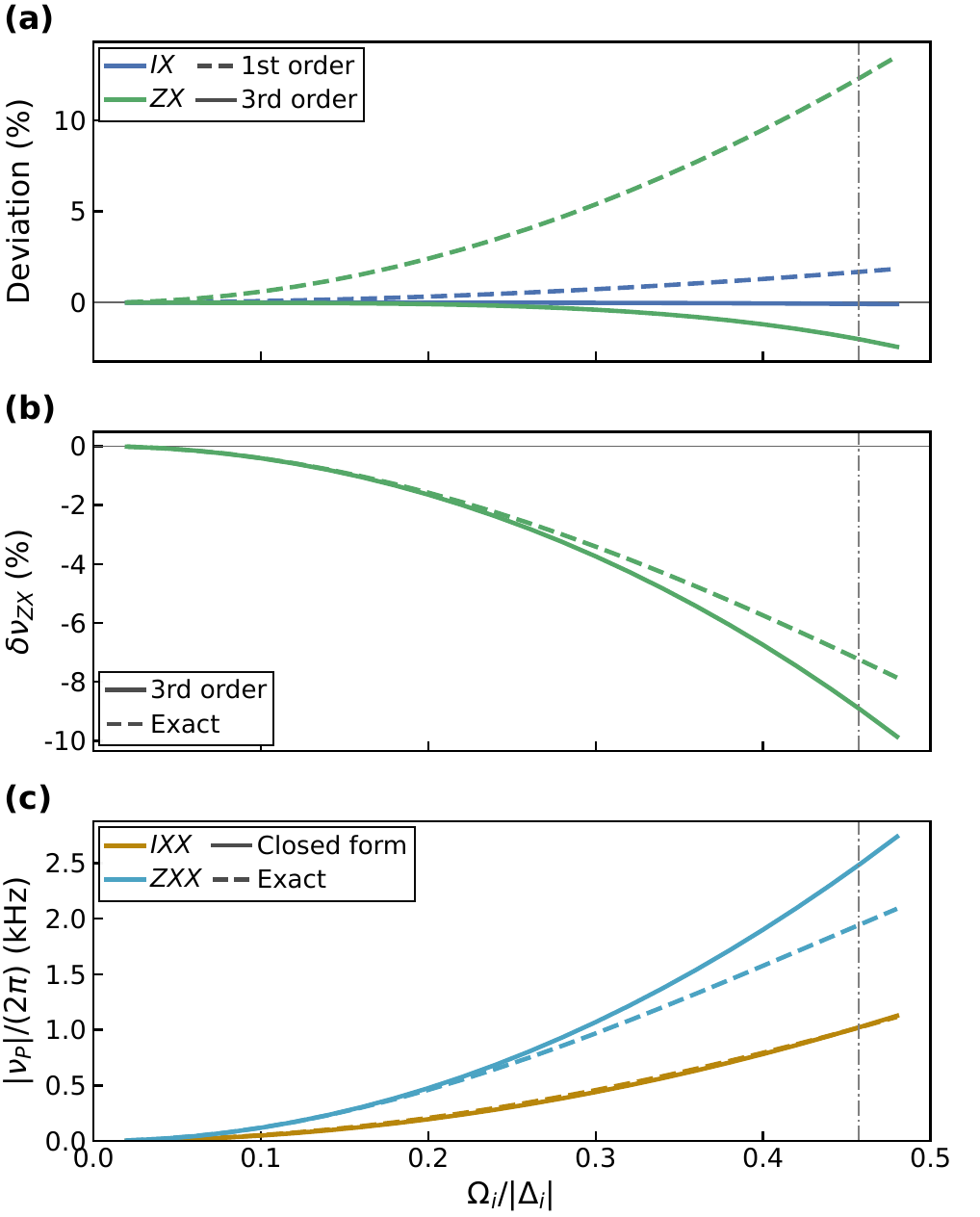}
\caption{\label{fig:appendix_a_drive_coefficients}Rates $\nu_P/(2\pi)$ at equal normalized drives for the parameters of Table~\ref{tab:device}. (a) Deviation of the $IX$ (mean of $IXI$ and $IIX$) and $ZX$ (mean of $ZXI$ and $ZIX$) rates at first order (dashed) and up to third order in the drive (solid) from the exact Floquet result. (b) Change $\delta\nu_{ZX}$ of the $ZX$ rate caused by the second tone, up to third order (solid) and exact (dashed). (c) $|IXX|$ and $|ZXX|$ from the closed forms (solid) and exact (dashed). The dash-dotted lines mark the drive that matches the mean $ZX$ rate of the experimental gate.}\end{figure}
\fi
At a common normalized drive of $0.457$, a simulated two-tone CR pulse (Appendix~\ref{app:numerical}) reproduces the mean conditional rate of the experimental gate. Figure~\ref{fig:appendix_a_drive_coefficients}(b) shows the change of $\nu_{ZX}$ caused by the second tone, and Fig.~\ref{fig:appendix_a_drive_coefficients}(c) compares the closed forms of $IXX$ and $ZXX$, Eqs.~(\ref{eq:main_ixx_coefficient}) and (\ref{eq:zxx_closed_app}), with the exact rates. Up to third order, $\nu_{ZX}$ agrees with the exact result within $1.2\%$ for $\Omega_i/|\Delta_i|\leq0.4$ and $2.4\%$ at $0.48$, and $\nu_{IX}$ within $0.1\%$. At weak drive, the exact $IXX$ exceeds Eq.~(\ref{eq:main_ixx_coefficient}) by $7.5\%$, a difference of fourth order in the couplings that falls below $0.1\%$ when both couplings are reduced tenfold. At the matched drive, the two agree within $0.2\%$, whereas Eq.~(\ref{eq:zxx_closed_app}) exceeds the exact $ZXX$ by $28\%$. The second tone reduces the exact mean $ZX$ rate by $7.2\%$ at this drive.
\iflatexml\par
\begin{figure}[t]
\centering
\includegraphics[clip,width=\columnwidth]{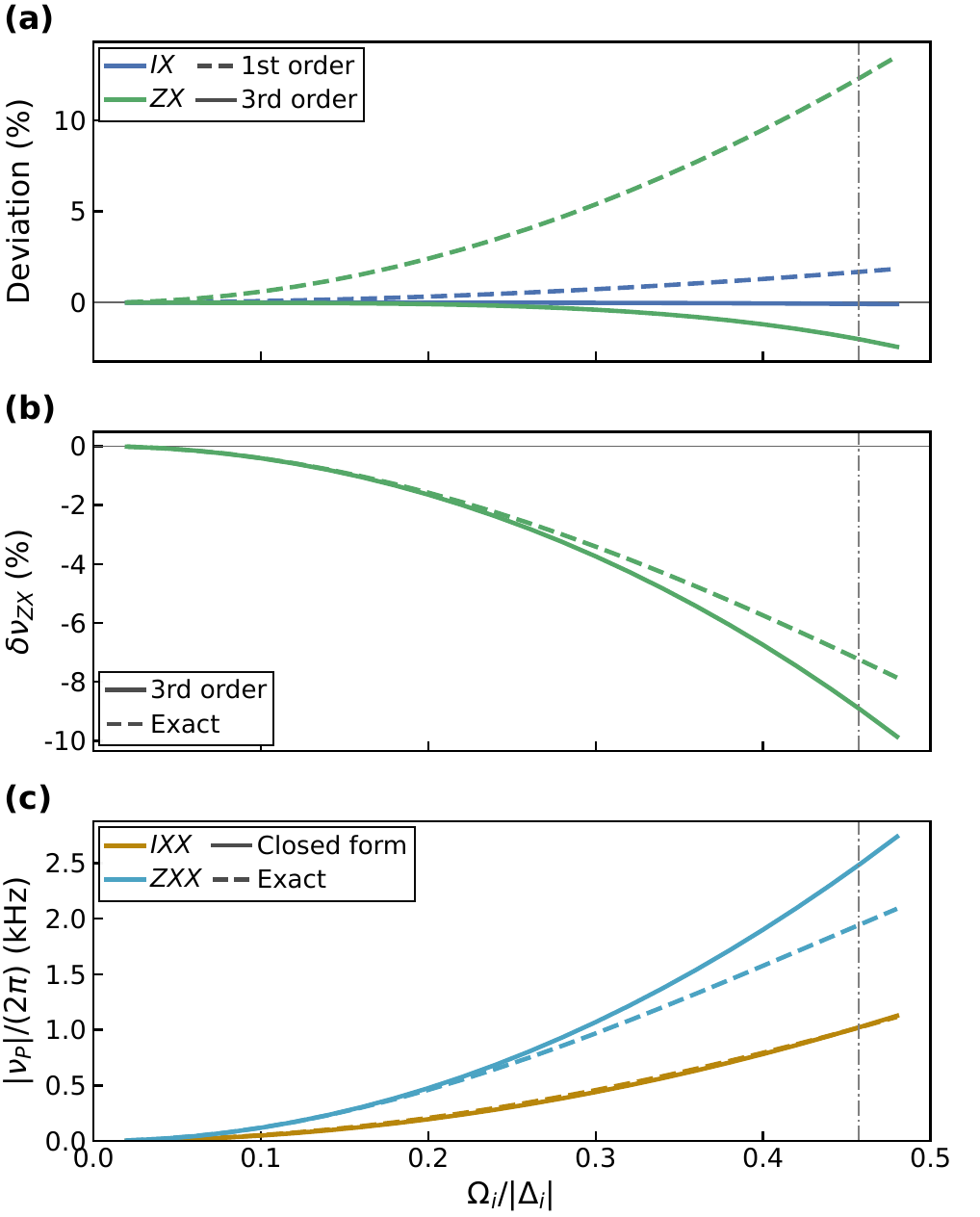}
\caption{\label{fig:appendix_a_drive_coefficients}Rates $\nu_P/(2\pi)$ at equal normalized drives for the parameters of Table~\ref{tab:device}. (a) Deviation of the $IX$ (mean of $IXI$ and $IIX$) and $ZX$ (mean of $ZXI$ and $ZIX$) rates at first order (dashed) and up to third order in the drive (solid) from the exact Floquet result. (b) Change $\delta\nu_{ZX}$ of the $ZX$ rate caused by the second tone, up to third order (solid) and exact (dashed). (c) $|IXX|$ and $|ZXX|$ from the closed forms (solid) and exact (dashed). The dash-dotted lines mark the drive that matches the mean $ZX$ rate of the experimental gate.}\end{figure}
\fi

\section{\label{app:experimental_methods}Experimental Setup}
\subsection{\label{appsub:control_electronics}Control electronics and output limit}
The processor is operated at approximately $20$~mK in a dilution refrigerator with magnetic and radiation shielding. Control lines are attenuated and filtered at cryogenic stages, and readout signals are amplified by a high-electron-mobility transistor amplifier at $4$~K. Each qubit is driven through one output channel of the controller, in which the waveforms, sampled every $2$~ns, pass through interpolation filters to a 12-GS/s digital-to-analog converter, followed by a $5.8$-GHz low-pass filter on the control line~\cite{kurimoto2026quel1se}. Each drive line is normalized by its single-qubit Rabi calibration, in which the full-scale output corresponds to a resonant Rabi frequency of $\Omega_{\max}/(2\pi)\approx505$~MHz on the control qubit ($228$ and $323$~MHz on targets~1 and 2).

\subsection{\label{appsub:readout}Readout and state initialization}
In process tomography, MEADD, and cluster-state measurements, we assign each qubit a binary outcome at each readout with a two-state Gaussian-mixture classifier, and in the leakage measurements we use three-level readout (Appendix~\ref{app:leakage_measurement}). Residual thermal excitation leaves some qubits outside $|0\rangle$ at the start, acting as a state-preparation error. In process tomography, MEADD, leakage, and cluster-state measurements, we therefore herald the initial state by measuring all qubits before state preparation and keeping only shots in which every qubit is assigned to $|0\rangle$, without an additional confidence threshold. For the triplet of Table~\ref{tab:device}, a qubit prepared in $|0\rangle$ is read as $|1\rangle$ with probability $6.6\%$, $1.5\%$, and $3.2\%$ for $Q_{\mathrm{c}}$, $Q_{\mathrm{t}1}$, and $Q_{\mathrm{t}2}$ without heralding, an upper bound on its thermal population, and with probability $0.35\%$, $0.40\%$, and $0.19\%$ with heralding. Heralding keeps $85$--$88\%$ of the shots in the three-qubit measurements and about $64\%$ in the seven-qubit cluster-state measurements.

\section{\label{app:target_drives}\label{app:drive_response}Target-Drive Strength}

In the simulated gates of Appendix~\ref{app:numerical}, we choose the target-drive strength according to the first rotary condition of Ref.~\cite{sundaresan2020reducing} and then reoptimize the CR parameters at this fixed strength. The error angles of these gates are defined as in Sec.~\ref{sec:theory}. We take them from the unitary polar factor of the computational block of the noiseless propagator, after removing optimized local rotations, namely a $Z$ rotation of the control and arbitrary rotations of each target. We give the strength of the tone on target~$j$ as the Rabi frequency $\Omega_{\mathrm{R}j}$ that it drives on that target, equal on both targets. As shown in Fig.~\ref{fig:target_drive}(a), the coherent infidelity of the 512-ns gate decreases from $0.36\%$ without target drives to $0.037\%$ at the adopted strength ($\Omega_{\mathrm{R}j}/2\pi=7.8$~MHz) and remains below $0.2\%$ from this strength to $43$~MHz.
\iflatexml\par
\begin{figure}[t]
\centering
\includegraphics[clip,width=\columnwidth]{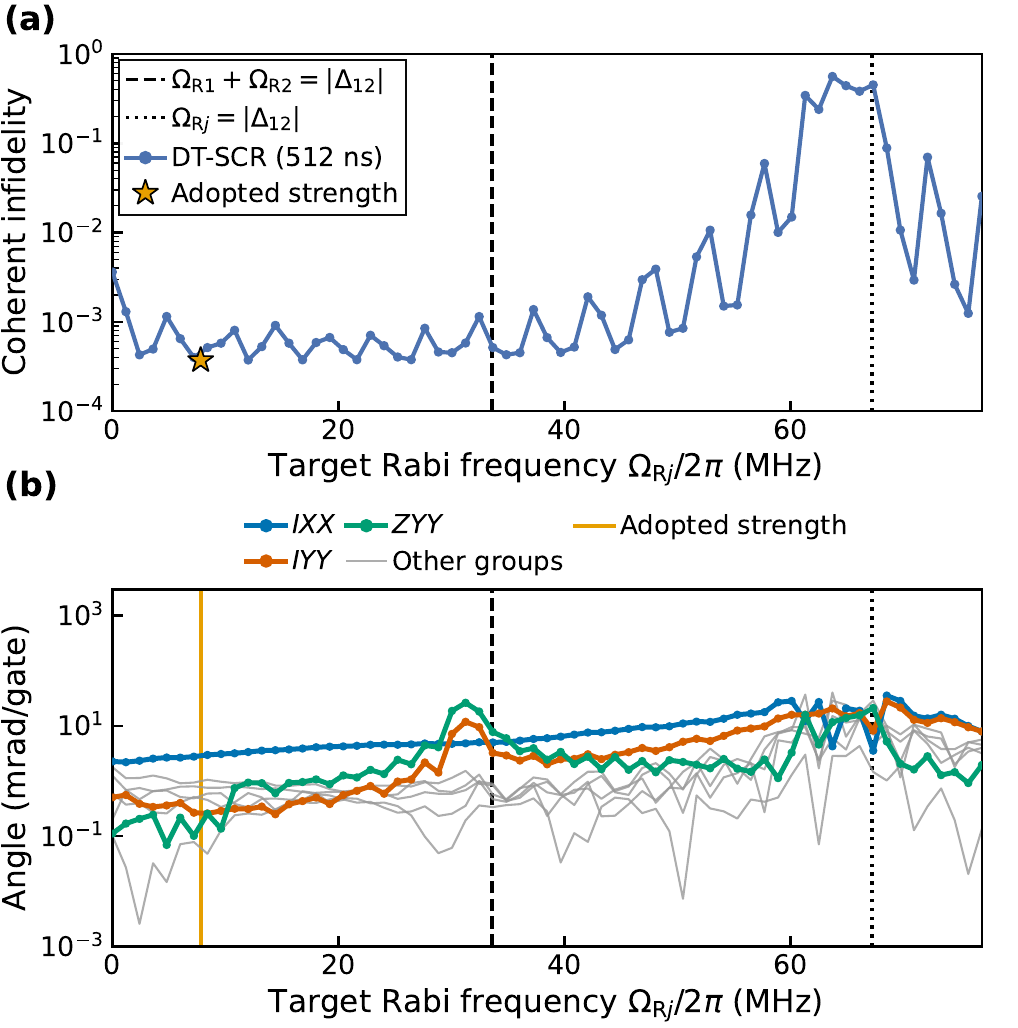}
\caption{\label{fig:target_drive}Target drive of the simulated DT-SCR gate (512~ns) versus the target Rabi frequency $\Omega_{\mathrm{R}j}$, equal on both targets. (a) Coherent infidelity, with the adopted strength (star). (b) Mixed-target error angles per gate of the terms of $\mathcal M$; each term includes the terms obtained by replacing $Y$ with $Z$ on the targets, which the target tones mix (root sum of squares). The dashed and dotted lines mark $\Omega_{\mathrm{R}1}+\Omega_{\mathrm{R}2}=|\Delta_{12}|$ and $\Omega_{\mathrm{R}j}=|\Delta_{12}|$.}
\end{figure}
\fi

Stronger target tones increase the mixed-target rotation. As shown in Fig.~\ref{fig:target_drive}(b), $IXX$ grows from $-2.3$~mrad without a tone to $-9.4$~mrad at $48$~MHz and about $-28$~mrad at $60$~MHz; the effective Hamiltonian of Sec.~\ref{sec:theory} does not include the target tone. When the two target Rabi frequencies sum to the target--target detuning, the dressed target states become degenerate, and the $IYY$ and $ZYY$ groups peak at $12$ and $26$~mrad at $\Omega_{\mathrm{R}j}/2\pi=31.3$~MHz, slightly below the dashed line $\Omega_{\mathrm{R}1}+\Omega_{\mathrm{R}2}=|\Delta_{12}|$ ($\Delta_{12}/2\pi=67$~MHz). The Rabi frequency $\Omega_{\mathrm{R}j}$ counts only the target tone. Each target is also driven by the unconditional $IX$ term of its CR tone, $2.2$ and $2.0$~MHz at this drive (Appendix~\ref{app:hamiltonian}). The total Rabi frequencies at the peak, $33.5$ and $33.3$~MHz, therefore sum to $|\Delta_{12}|$ within the $1.2$-MHz sampling step. At the adopted strength, applying the MEADD estimator of Appendix~\ref{app:meadd} to the simulated gate gives $IXX=-2.38$~mrad per gate and a $ZYY$ group below $0.3$~mrad; $ZXX$ and the four $XY/YX$ groups remain below $1.8$~mrad up to $43$~MHz.

When a single target Rabi frequency approaches $|\Delta_{12}|$, the gate fails between $58$ and $67$~MHz in Fig.~\ref{fig:target_drive}(a). Even after reoptimization at fixed tone strength, the conditional rotations reach $0.6$--$1.8$~rad instead of $\pi/2$ and tilt from $X$ toward $Y$ and $Z$, while mixed-target terms stay below $0.06$~rad and endpoint leakage below $0.16\%$.

These conditions follow from the exchange between the targets mediated by the control. With the control in $|0\rangle$, its static coupling is $J_{12}=(J_1J_2/2)(1/\Delta_1+1/\Delta_2)$, $|J_{12}|/2\pi=60.6$~kHz for Table~\ref{tab:device}; with the control in $|1\rangle$, the anharmonicity of the control reduces it to $30.9$~kHz, and the drive adds the smaller $IXX$ term of Sec.~\ref{sec:theory}. In the frame of the two target tones, this exchange, $(X_{\mathrm{t}1}X_{\mathrm{t}2}+Y_{\mathrm{t}1}Y_{\mathrm{t}2})/2$, rotates at $|\Delta_{12}|$ and averages out. Each tone dresses its target along $X$, so that $Y_{\mathrm{t}j}$ and $Z_{\mathrm{t}j}$ rotate at $\Omega_{\mathrm{R}j}$ while $X_{\mathrm{t}j}$ does not. The exchange then contains components at $|\Delta_{12}|$, $|\Delta_{12}|\pm\Omega_{\mathrm{R}j}$, and $|\Delta_{12}|\pm(\Omega_{\mathrm{R}1}\pm\Omega_{\mathrm{R}2})$, which become static when $\Omega_{\mathrm{R}j}=|\Delta_{12}|$ or $\Omega_{\mathrm{R}1}+\Omega_{\mathrm{R}2}=|\Delta_{12}|$, the dotted and dashed lines of Fig.~\ref{fig:target_drive}. Near these conditions, the exchange mixes the dressed target states. The part that flips one target tilts the conditional rotations. The part that flips both targets, from products of $Y_{\mathrm{t}j}$ and $Z_{\mathrm{t}j}$ on the two targets, produces the $IYY$ and $ZYY$ peaks at $\Omega_{\mathrm{R}1}+\Omega_{\mathrm{R}2}\simeq|\Delta_{12}|$, the latter through the control dependence of the exchange.

\section{\label{app:numerical}\label{app:simulation_protocol}\label{appsub:simulation_model}Simulation Model and Pulse Optimization}

\subsection{\label{appsub:simulation_model_chain}Model and output chain}
We perform pulse optimization and Lindblad evaluation in QuTiP~\cite{johansson2012qutip} with a maximum time step of $0.05$~ns. We keep $(7,4,4)$ transmon levels for the control and the two targets in most three-qubit gates (up to $(12,6,6)$ at the shortest durations) and $(7,4)$ levels for the control and the target when optimizing a single $ZX90$ alone.

We model the output chain of Appendix~\ref{app:experimental_methods} from its documentation~\cite{kurimoto2026quel1se,adi_ad9082_ug1578}, including the interpolation filters, the sample-and-hold response of the converter and its image, and a seventh-order Chebyshev model of the low-pass filter. We normalize each drive line to its full-scale Rabi frequency. For each CR tone, we fit an additional gain factor to the conditional rotation rates measured by single-tone Hamiltonian tomography. The fitted factors are 1.25 and 1.13 for targets 1 and 2, respectively. With these factors and the frequency response of the output chain, the calibrated pulse amplitudes correspond to drive strengths $\Omega_i/(2\pi)$ of 294.7 and 253.7~MHz on targets~1 and 2 for DT-SCR and 277.8 and 240.9~MHz for sequential CNOT. With the pulses fixed, replacing this chain by a plain 2-ns sample hold lowers the noiseless fidelities of the optimal gates by $4.7\%$ for DT-SCR and $2.5\%$ for sequential CNOT, whereas removing the image or changing the filter model changes them by at most $0.15\%$.

\subsection{\label{appsub:numerical_calibration}Pulse optimization}
Each conditional rotation comprises two CR pulses of opposite sign and two $32$-ns DRAG $\pi$ pulses on the control. Every CR pulse carries cancellation and rotary tones on the target (Appendix~\ref{app:target_drives}). In sequential CNOT, we add a 32-ns DD $\pi$ pulse on the idle target at the center of each CR pulse. With CR pulses of duration $D_{\mathrm{CR}}$, the gates last $2D_{\mathrm{CR}}+64$~ns for DT-SCR and $4D_{\mathrm{CR}}+128$~ns for sequential CNOT; we optimize them from $256$ and $320$~ns, respectively, to $1280$~ns in $32$-ns steps. Each conditional rotation is first optimized alone over seven parameters, the CR amplitude, the cancellation quadratures, the CR and cancellation DRAG coefficients, the CR detuning, and the CR phase; for DT-SCR, we then optimize all fourteen jointly. Sequential CNOT is propagated as one continuous sequence. We optimize the pulses with the covariance matrix adaptation evolution strategy (CMA-ES)~\cite{hansen2016cma} on the noiseless propagator. The objective is the leakage-aware average gate fidelity~\cite{pedersen2007fidelity,wood2018leakage}
\begin{equation}
\begin{aligned}
F&=\frac{dF_{\mathrm{e}}+s}{d+1},\qquad s=\frac{\|\Pi_{\mathrm{comp}}U\Pi_{\mathrm{comp}}\|_{\mathrm{F}}^2}{d},\\
F_{\mathrm{e}}&=\frac{|\mathrm{Tr}(U_{\mathrm{ideal}}^\dagger\Pi_{\mathrm{comp}}U\Pi_{\mathrm{comp}})|^2}{d^2},
\end{aligned}
\label{eq:leaky_average_fidelity}
\end{equation}
where $d$ is the computational dimension, $\Pi_{\mathrm{comp}}$ projects onto the computational subspace, and $U_{\mathrm{ideal}}=\exp[-i\pi(ZXI+ZIX)/4]$, with output virtual-$Z$ rotations optimized for each gate.

\subsection{\label{appsub:noisy_evaluation}Noisy evaluation}
We evaluate the optimized gates under a Lindblad model and split their infidelity into static, coherent, and incoherent parts. The bare endpoint leakage $L_{\mathrm{end}}=1-s$ includes the population that the static couplings alone place outside the computational subspace, for example by mixing $|1\rangle_{\mathrm{c}}|1\rangle_{\mathrm{t}i}$ with $|0\rangle_{\mathrm{c}}|2\rangle_{\mathrm{t}i}$. Computed from the static eigenstates and averaged over the eight computational inputs, this static admixture is $0.077\%$ for the parameters of Table~\ref{tab:device}, close to the $0.080\%$ bare endpoint leakage of the 512-ns DT-SCR gate. Because this population is static level mixing, we add it back to the simulated fidelities of Fig.~\ref{fig:fidelity_comparison} and Table~\ref{tab:gate_summary}. For the noisy evolution, we use the measured coherence times $T_1$ and $T_2$ of each qubit $q$ (Table~\ref{tab:device}) and the collapse operators
\begin{equation}
\frac{a_q}{\sqrt{T_1}},\qquad \sqrt{2\gamma_\phi}\,n_q,
\label{eq:lindblad_collapse_operators}
\end{equation}
where $\gamma_\phi=1/T_2-1/(2T_1)$ is the pure-dephasing rate, and Eq.~(\ref{eq:leaky_average_fidelity}) then applies with the channel's entanglement fidelity and mean survival. The simulated leakage per gate in Sec.~\ref{subsec:mixed_leakage} is the control population outside the computational subspace after one noisy gate minus that after a noisy idle of equal duration, averaged over the eight computational inputs. Without noise, the control population after the gate is $0.014\%$ for DT-SCR and $0.015\%$ for sequential CNOT, and adding energy relaxation alone changes it by less than $0.001\%$. In Fig.~\ref{fig:gate_evaluation}(a), we subtract the static admixture from the noiseless infidelity to obtain the simulated coherent part. The incoherent part is the difference between the noisy and noiseless infidelities.

\iflatexml\else\begin{figure}[t]
\centering
\includegraphics[clip,width=\columnwidth]{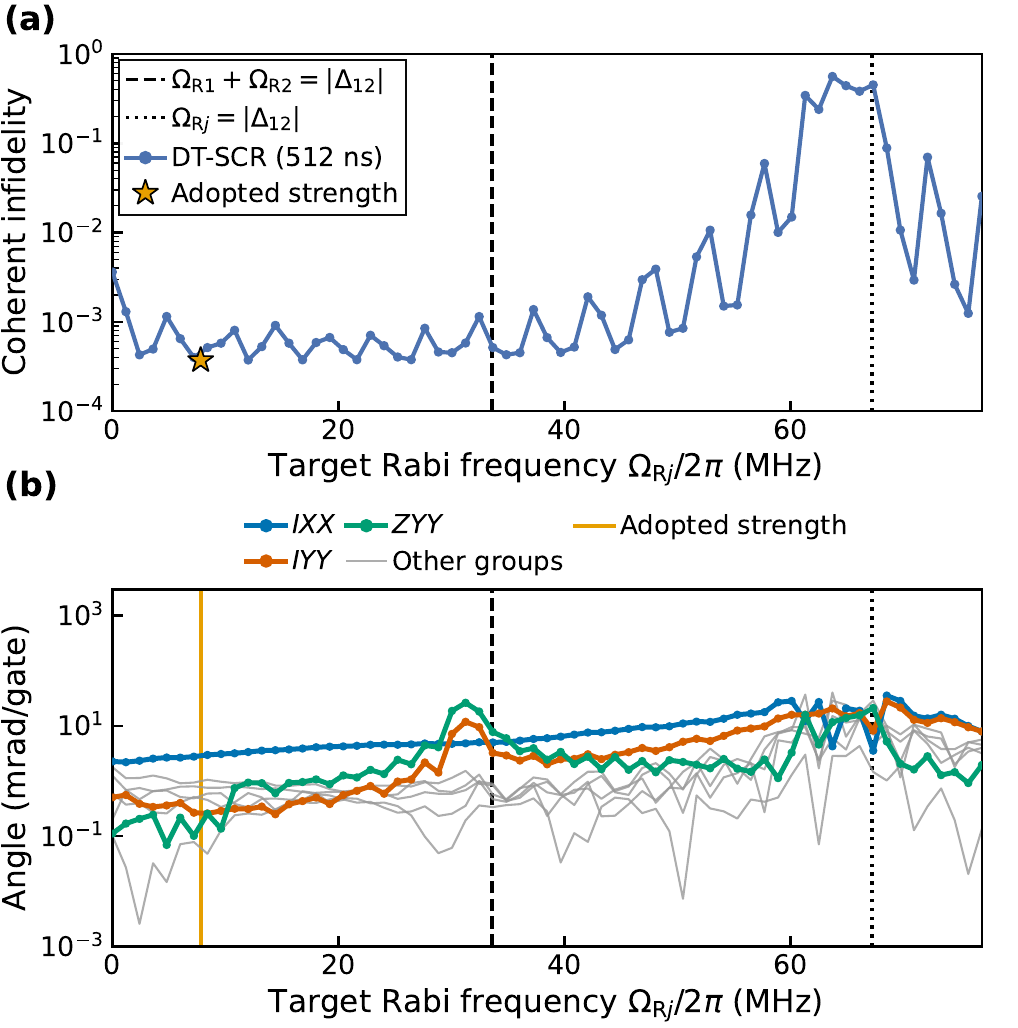}
\caption{\label{fig:target_drive}Target drive of the simulated DT-SCR gate (512~ns) versus the target Rabi frequency $\Omega_{\mathrm{R}j}$, equal on both targets. (a) Coherent infidelity, with the adopted strength (star). (b) Mixed-target error angles per gate of the terms of $\mathcal M$; each term includes the terms obtained by replacing $Y$ with $Z$ on the targets, which the target tones mix (root sum of squares). The dashed and dotted lines mark $\Omega_{\mathrm{R}1}+\Omega_{\mathrm{R}2}=|\Delta_{12}|$ and $\Omega_{\mathrm{R}j}=|\Delta_{12}|$.}
\end{figure}
\fi
\iflatexml\else\begin{figure*}[t]
\centering
\includegraphics[clip,width=\textwidth]{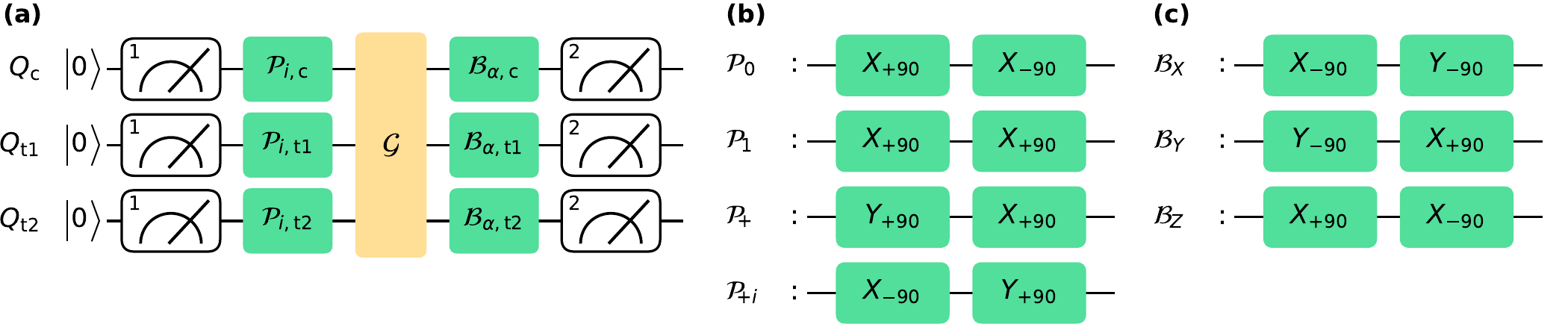}
\caption{\label{fig:pt_workflow}Sequence and pulses of process tomography. (a) Heralding readout, preparation $\mathcal P_i$, gate $\mathcal G$, basis
rotation $\mathcal B_\alpha$, and final readout for each of the $1728$ settings. (b) Input-state preparation and (c)
measurement-basis pulses.}
\end{figure*}
\fi
\subsection{\label{appsub:drive_response}\label{appsub:diagnostic_extraction}Two-tone probe and coefficient extraction}
To isolate the two-tone drive, we simulate one noiseless CR pulse with both tones at the target frequencies of Table~\ref{tab:device}. We call this pulse the two-tone probe. The probe has two 16-ns ramps and a 96-ns flat top, without echo, cancellation, or rotary tones. We simulate it with $(10,4,4)$ levels and without the output chain. During its flat top, we rotate the control and target~1 at $\omega_{\mathrm{t}1}$ and target~2 at $\omega_{\mathrm{t}2}$, propagate over integer beat periods $T_{\mathrm{b}}=2\pi/|\Delta_{12}|$, and transform back to the qubit frames before coefficient extraction. The amplitudes are set by the normalized drives $\Omega_i/|\Delta_i|$, and the angles per $ZX90$ are
\begin{equation}
\theta_P=\frac{\pi\nu_P}{2\nu_{ZX}},
\label{eq:mixed_target_angle}
\end{equation}
where $\nu_{ZX}$ is the mean $ZX$ rate defined in Appendix~\ref{app:hamiltonian}. At the normalized drive $\Omega_i/|\Delta_i|=0.457$, the two-tone probe gives $\nu_{ZX}/2\pi=0.601$~MHz and a $7.3\%$ reduction from adding the second tone, close to the exact Floquet result of Appendix~\ref{app:hamiltonian}.

We extract the coefficients from the projected relative propagator $\Pi_{\mathrm{comp}}U_{\mathrm{ref}}^\dagger(t)U(t)\Pi_{\mathrm{comp}}$, where $U_{\mathrm{ref}}$ includes the driven control and the idle targets with both control--target couplings set to zero. Each control-diagonal $4\times4$ block is replaced by its unitary polar factor with its common phase removed, which gives target unitaries $V_b(t)$, $b=0,1$. At sampling offsets spanning one beat period, we fit a traceless Hermitian target Hamiltonian $H_b$ to $V_b(t_0+\tau)V_b^\dagger(t_0)\simeq e^{-iH_b\tau/\hbar}$ at beat-period-spaced points inside the flat top, and combine
\begin{equation}
H_{\mathrm{eff}}=I_{\mathrm{c}}\otimes\frac{H_0+H_1}{2}+Z_{\mathrm{c}}\otimes\frac{H_0-H_1}{2}.
\label{eq:conditional_fit_blocks}
\end{equation}
The signed coefficients are averaged over the offsets, and the values without drive are subtracted. Shifting or shortening the fitting window changes the angles by at most $0.3$~mrad.

\subsection{\label{appsub:numerical_checks}Numerical checks}
For every simulated gate at or above the optimal durations, halving the time step or adding one level changes the noiseless fidelity by at most $0.0015\%$ and the error angles by at most $0.042$~mrad; below them, one more control level changes the fidelity of sequential CNOT at $352$ and $384$~ns by $1.8\%$ and $3.1\%$. For the two-tone probe and the collision maps, the corresponding changes stay below $0.033$~mrad in the angles and $0.0003\%$ in the leakage.
\iflatexml\else\begin{figure*}[t]
\centering
\includegraphics[clip,width=\textwidth]{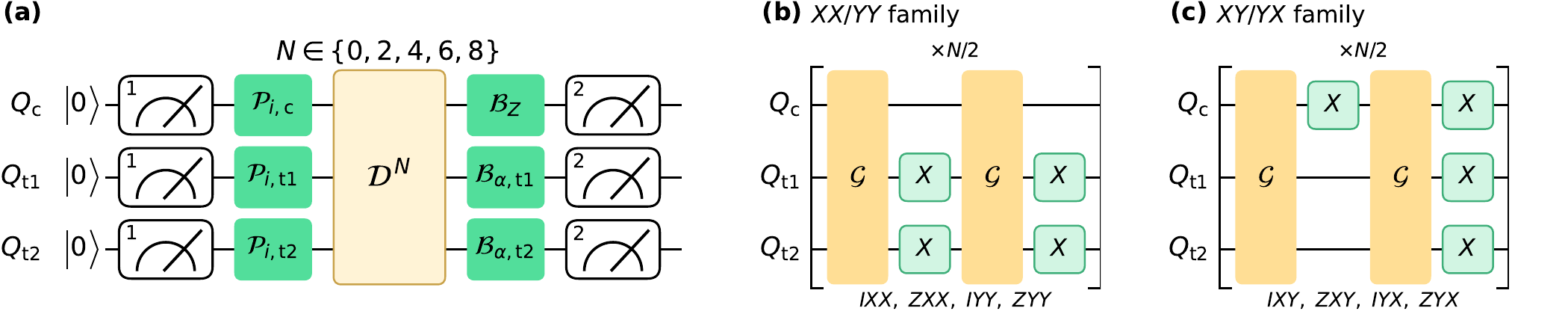}
\caption{\label{fig:meadd_appendix}Sequence and cycles of MEADD. (a) Heralding readout, preparation $\mathcal P_i$, $N$ gates in the block $\mathcal D^N$, measurement-basis rotation $\mathcal B$, and final readout. (b),~(c) Two-gate cycles of the $XX/YY$ and $XY/YX$ families, repeated $N/2$ times, with the $X$ $\pi$ pulses applied after each gate; below each cycle, the terms that it accumulates.}
\end{figure*}
\fi

\section{\label{app:calibration}DT-SCR Calibration}
In the calibration of Sec.~\ref{subsec:calibration_procedure}, we fit the damped Bloch-vector evolution of both targets, measured in the same acquisition by CR Hamiltonian tomography, with the control prepared in $|0\rangle$ and $|1\rangle$. The half-sum and half-difference of the fits separate the unconditional and conditional rotations, with complex transverse rates
\begin{equation}
\begin{aligned}
u_1&=\nu_{IXI}+i\nu_{IYI},&u_2&=\nu_{IIX}+i\nu_{IIY},\\
v_1&=\nu_{ZXI}+i\nu_{ZYI},&v_2&=\nu_{ZIX}+i\nu_{ZIY},
\end{aligned}
\label{eq:calibration_vectors}
\end{equation}
from which we compute four errors, namely the cancellation error $\epsilon_{\mathrm{canc}}=(|u_1|^2+|u_2|^2)^{1/2}$, the phase error $\epsilon_\phi=\{[\operatorname{Im}(v_1)]^2+[\operatorname{Im}(v_2)]^2\}^{1/2}$, the balance error $\epsilon_{\mathrm{bal}}=\bigl||v_1|-|v_2|\bigr|$, and the local target-$Z$ error $\epsilon_Z=(\nu_{IZI}^2+\nu_{IIZ}^2)^{1/2}$. Errors are quoted as $\epsilon/(2\pi)$. For each Hamiltonian tomography acquisition, we use $4096$ heralded shots per setting and flat-top pulses without echo or rotary tones, so that the fits give the Hamiltonian rates during the CR drive.

Before the iteration, we remove the local $Z$ rate of each target by sweeping its drive frequency, the common carrier frequency of the CR tone, the cancellation tone, and the rotary tone at that target. With the control and the targets in $|0\rangle$, the gate ideally leaves the target on the $Y$ axis, and a residual $Z$ rotation turns it toward $X$. We therefore select the frequency at which the measured $\langle X\rangle$ of the target crosses zero. For the 512-ns gate, this shifts the drive frequency of $Q_{\mathrm{t}2}$ by about $0.14$~MHz, while $Q_{\mathrm{t}1}$ needs no shift.

The damped updates of the CR phase $\phi_j$, the CR amplitude $A_j$, and the complex cancellation phasor $c_j$ of each target are
\begin{equation}
\begin{aligned}
\delta\phi_j&=-\xi_\phi\arg(v_j),\\
\delta\ln A_j&=\xi_{\mathrm{bal}}\ln\frac{|v_1|+|v_2|}{2|v_j|},\\
\delta c_j&=-\xi_{\mathrm{canc}}f_j(|u_j|)e^{i\arg(u_j)},
\end{aligned}
\label{eq:calibration_updates}
\end{equation}
where $f_j$ converts a rotation rate into the cancellation amplitude that produces the same Rabi frequency on $Q_{\mathrm{t}j}$, and $\xi_\phi,\xi_{\mathrm{bal}},\xi_{\mathrm{canc}}\in(0,1)$ are damping gains that bound the step sizes. After each amplitude update, we rescale both CR amplitudes by a common factor to keep $A_1+A_2$ fixed. A cancellation tone drives only the unconditional rotation of its target, so its update uses only $u_j$, and the conditional rates $v_j$ are corrected by the phase and amplitude updates. We run the iteration for a chosen number of updates, or until all errors fall below chosen thresholds, and finally sweep the amplitude of each tone to set both conditional rotations to $ZX90$.

For the 512-ns gate, the largest final error is the cancellation error, $\epsilon_{\mathrm{canc}}/(2\pi)=17.6$~kHz. The calibrated CR tones use $50.1\%$ and $47.3\%$ of the full-scale output amplitude of the control electronics (Appendix~\ref{app:experimental_methods}), close to the $50.2\%$ and $48.3\%$ of the simulated 512-ns gate.

\section{\label{app:qpt}\label{appsub:pt_overview}\label{appsub:pt_recon}Process Tomography}
As shown in Fig.~\ref{fig:pt_workflow}(a), each gate is measured with $1728$ settings combining the input preparations $\{0,1,+,+i\}^{\otimes3}$ and measurement bases $\{X,Y,Z\}^{\otimes3}$, using $2048$ shots per setting in each of five repeats. The preparation and basis rotations in Figs.~\ref{fig:pt_workflow}(b) and \ref{fig:pt_workflow}(c) are built from calibrated single-qubit $\pi/2$ pulses. We obtain readout-mitigated Pauli expectations from the classified outcomes (Appendix~\ref{app:experimental_methods}) by tensor-product assignment-matrix inversion, with readout calibration repeated during acquisition.
\iflatexml\par
\begin{figure*}[t]
\centering
\includegraphics[clip,width=\textwidth]{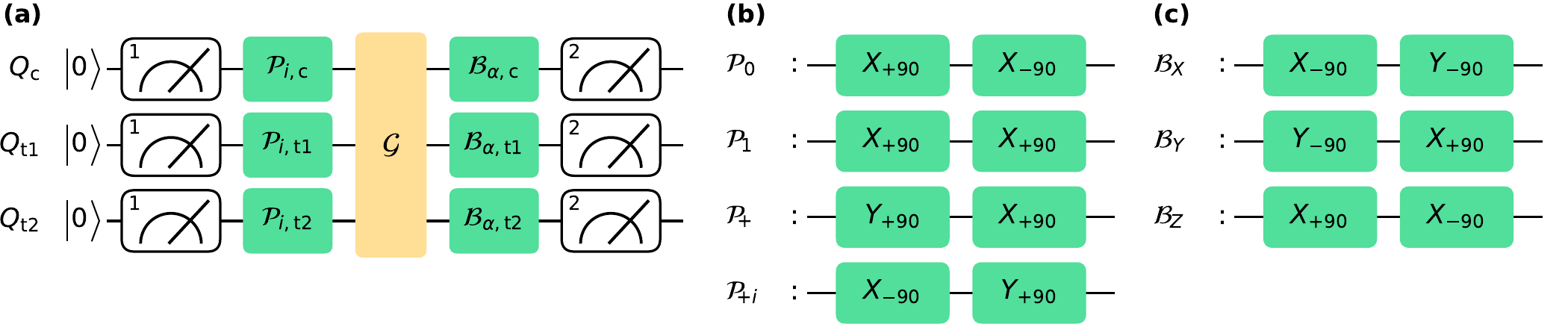}
\caption{\label{fig:pt_workflow}Sequence and pulses of process tomography. (a) Heralding readout, preparation $\mathcal P_i$, gate $\mathcal G$, basis
rotation $\mathcal B_\alpha$, and final readout for each of the $1728$ settings. (b) Input-state preparation and (c)
measurement-basis pulses.}
\end{figure*}
\fi

The PTM and its linear-inversion estimate are~\cite{greenbaum2015gst}
\begin{equation}
R_{ij}=\frac{\mathrm{Tr}[P_i\mathcal E(P_j)]}{d},\qquad R=C_{\mathrm{out}}\,\mathrm{pinv}(C_{\mathrm{in}}),
\label{eq:ptm_linear_inversion}
\end{equation}
where $\mathcal E$ is the reconstructed channel, $P_i$ are three-qubit Pauli operators, $d=8$, the columns of $C_{\mathrm{in}}$ are the ideal input Pauli expectation vectors and those of $C_{\mathrm{out}}$ the measured output ones, and $\mathrm{pinv}$ is the Moore--Penrose pseudoinverse. Linear inversion is followed by a least-squares projection of the Choi matrix onto completely positive and trace-preserving (CPTP) channels within the computational subspace and an optimized output virtual-$Z$ frame~\cite{mckay2017efficient} relative to the ideal CNOTNOT operation.

The fitted output phases are larger than in simulation. They are $-38^\circ$ on the control and $-2^\circ$ on each target for DT-SCR, and $-14^\circ$ on the control and $6^\circ$ or less on the targets for sequential CNOT. The control phases are the same in all five repeats. The simulated DT-SCR gate needs less than $2^\circ$, so these phases arise from effects outside the model, such as classical crosstalk on the control. Because QPT is too costly for routine use, an application can instead calibrate the output phases of its whole circuit with a short scan, as for the cluster circuits of Appendix~\ref{app:cluster}.

From the error PTM $R_{\mathrm{err}}$ of Sec.~\ref{subsec:gate_evaluation}, the average gate fidelity~\cite{nielsen2002simple} is
\begin{equation}
F_{\mathrm{avg}}=\frac{\operatorname{Tr}(R_{\mathrm{err}})/d+1}{d+1}.
\label{eq:average_gate_fidelity_main}
\end{equation}
Reported fidelities include the errors of the preparation and basis pulses. Following the error-generator framework~\cite{blumekohout2022taxonomy}, we project the antisymmetric real part of $\ln R_{\mathrm{err}}$ onto the generators of Pauli rotations to obtain the coherent error $\exp(-\frac{i}{2}\sum_{P\ne I}\theta_P P)$. The coherent part of the infidelity in Fig.~\ref{fig:gate_evaluation}(a) is
\begin{equation}
\epsilon_{\mathrm{coh}}\simeq\frac{d}{d+1}\sum_{P\ne I}\sin^2(\theta_P/2),
\label{eq:coherent_pauli_error}
\end{equation}
where the sum runs over all nonidentity Pauli operators.

\section{\label{app:meadd}\label{app:repeated_gate}Mixed-Target Angles via MEADD}
\iflatexml\else\begin{figure*}[t]
\centering
\includegraphics[clip,width=\textwidth]{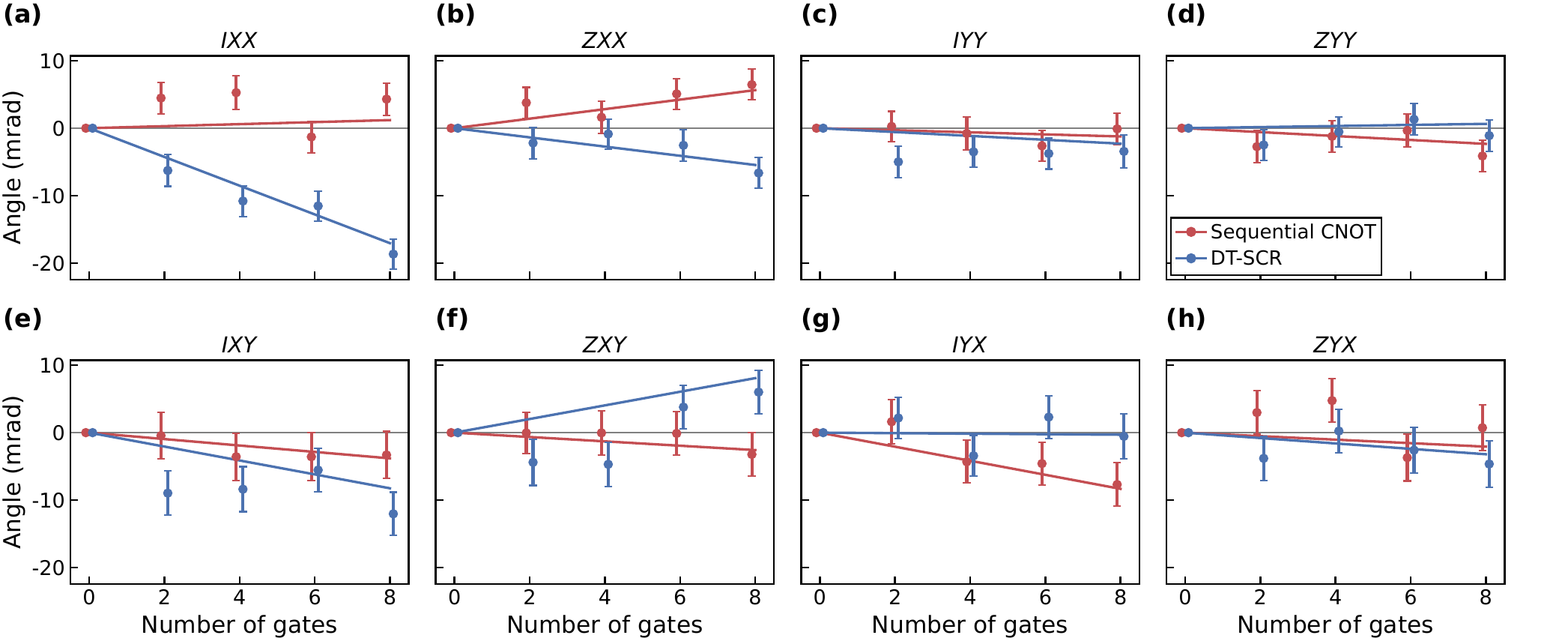}
\caption{\label{fig:meadd_terms}Accumulated MEADD angle of each term of $\mathcal M$ versus the number of gates for sequential CNOT and DT-SCR. Points show the estimates at each depth with bootstrap standard deviations, and lines show the fitted angle per gate times $N$, drawn without the fitted offsets of the preparation and measurement groups.}
\end{figure*}
\fi

We adapt MEADD~\cite{gross2024meadd} to estimate the rotation angles of $IP_2P_3$ and $ZP_2P_3$, where $P_2,P_3\in\{X,Y\}$ act on the two targets, for the families $XX/YY$ and $XY/YX$ independently of process tomography. As shown in Figs.~\ref{fig:meadd_appendix}(b) and \ref{fig:meadd_appendix}(c), each cycle applies the gate twice, each time followed by a layer of $X$ $\pi$ pulses. For the $XX/YY$ family, both layers act on both targets. For the $XY/YX$ family, the first layer acts on the control and the second on all three qubits. The ideal cycle is the identity up to a global phase, so the selected rotations accumulate linearly with the number of gates. For each of the eight computational basis inputs, we repeat the cycle to reach $N\in\{0,2,4,6,8\}$ gates and measure the targets in the $XX$, $XY$, $YX$, and $YY$ bases. We take four chronological repeats of $8192$ attempted shots per setting in the sequence of Fig.~\ref{fig:meadd_appendix}(a), with the heralding of Appendix~\ref{app:experimental_methods}.
\iflatexml\par
\begin{figure*}[t]
\centering
\includegraphics[clip,width=\textwidth]{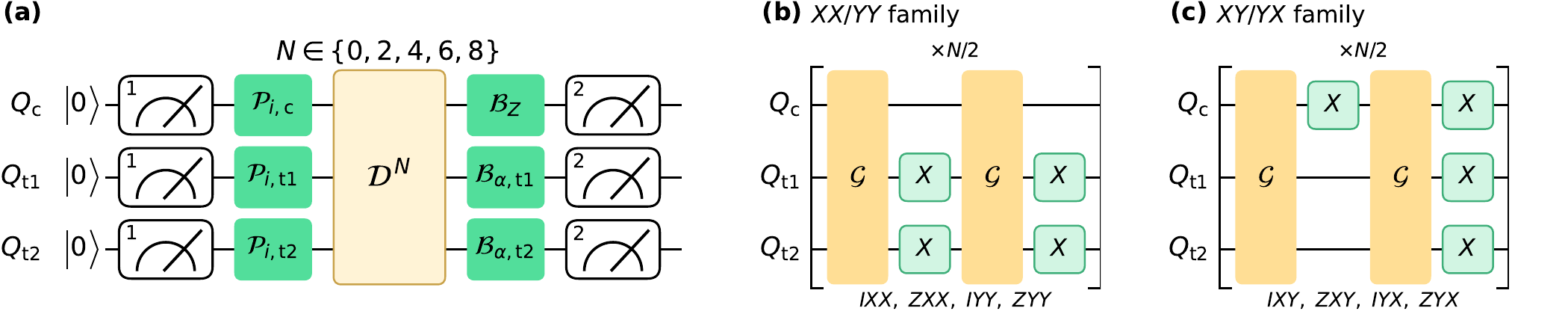}
\caption{\label{fig:meadd_appendix}Sequence and cycles of MEADD. (a) Heralding readout, preparation $\mathcal P_i$, $N$ gates in the block $\mathcal D^N$, measurement-basis rotation $\mathcal B$, and final readout. (b),~(c) Two-gate cycles of the $XX/YY$ and $XY/YX$ families, repeated $N/2$ times, with the $X$ $\pi$ pulses applied after each gate; below each cycle, the terms that it accumulates.}
\end{figure*}
\fi

After combining the target-parity signals with their known preparation and measurement signs, let $\theta_{P_2P_3}^{(b)}$ denote the target-pair angle per gate for the control prepared in $|b\rangle$. The control-$Z$ response changes sign between the two preparations, so
\begin{equation}
\theta_{IP_2P_3}=\frac{\theta_{P_2P_3}^{(0)}+\theta_{P_2P_3}^{(1)}}{2},\qquad
\theta_{ZP_2P_3}=\frac{\theta_{P_2P_3}^{(0)}-\theta_{P_2P_3}^{(1)}}{2}.
\label{eq:meadd_control_separation}
\end{equation}
We correct the readout with a time-interpolated joint assignment matrix, fit the angle per gate with separate intercepts for each preparation, measurement, and repeat group, and obtain uncertainties from a multinomial bootstrap over the counts. We obtain the idle floor of Sec.~\ref{subsec:mixed_leakage} by fitting duration-matched idle sequences in the same way. Figure~\ref{fig:meadd_terms} shows the accumulated angles of all eight terms. The accumulated angles of the $XY/YX$ family do not grow linearly with the number of gates ($\chi^2$ per degree of freedom of $2.3$ for DT-SCR and $7.8$ for sequential CNOT, compared with $1.1$ and $1.4$ for the $XX/YY$ family), so we report no angles per gate for this family.
\iflatexml\par
\begin{figure*}[t]
\centering
\includegraphics[clip,width=\textwidth]{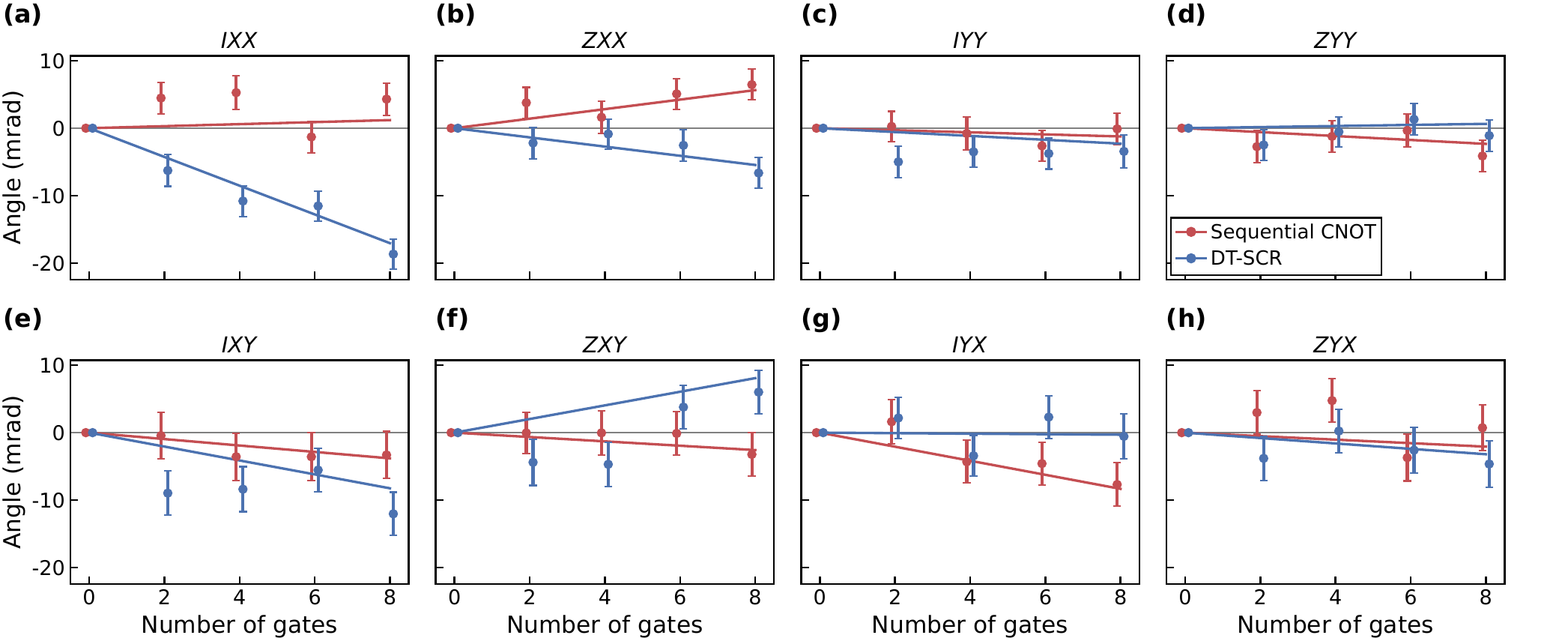}
\caption{\label{fig:meadd_terms}Accumulated MEADD angle of each term of $\mathcal M$ versus the number of gates for sequential CNOT and DT-SCR. Points show the estimates at each depth with bootstrap standard deviations, and lines show the fitted angle per gate times $N$, drawn without the fitted offsets of the preparation and measurement groups.}
\end{figure*}
\fi

\section{\label{app:leakage_measurement}\label{appsub:leakage_measurement}Leakage Measurements}
\iflatexml\else\begin{figure}[t]
\centering
\includegraphics[clip,width=\columnwidth]{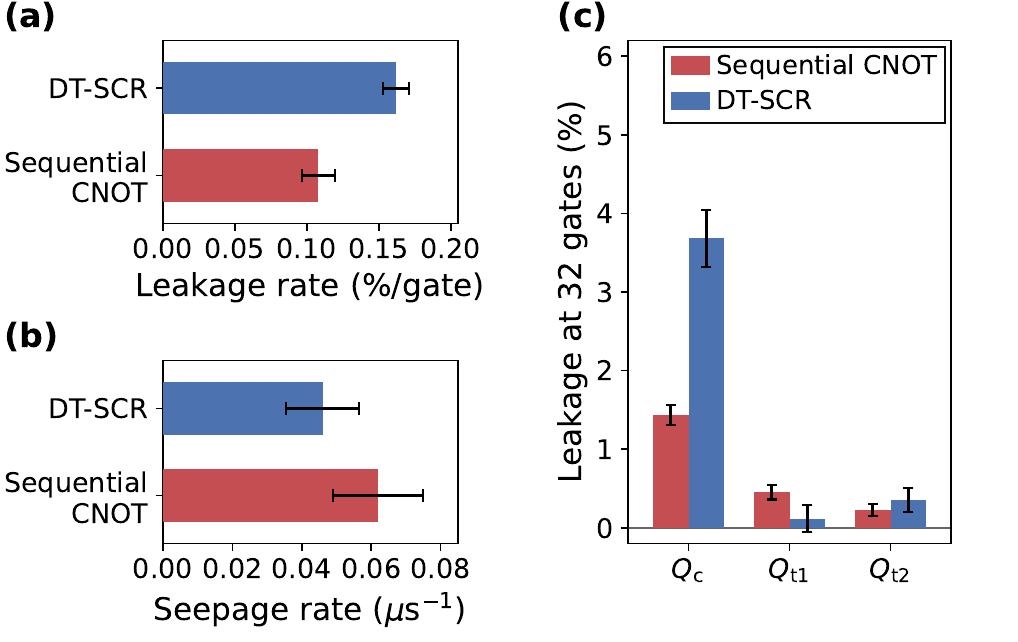}
\caption{\label{fig:leakage_diagnostics_appendix}Leakage--seepage fit results and leakage of each qubit. (a) Fitted leakage rate per gate and (b) seepage rate per unit time. (c) Leakage population of each qubit after 32 gates. Error bars are one standard deviation.}
\end{figure}
\fi
\iflatexml\else\begin{figure*}[t]
\centering
\includegraphics[clip,width=\textwidth]{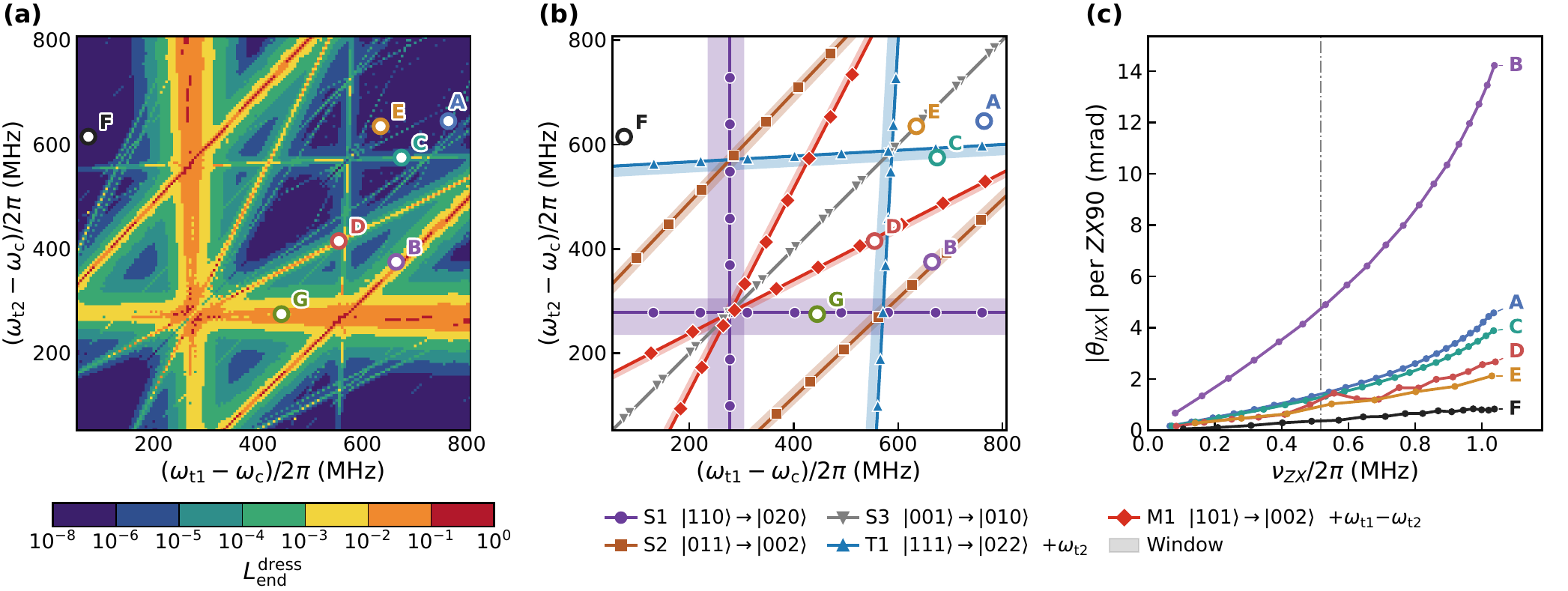}
\caption{\label{fig:multitone_map}Collision landscape of the model triplet (amplitudes for a nominal $500$-ns CR pulse).
(a) Duration-averaged dressed endpoint leakage $L_{\mathrm{end}}^{\mathrm{dress}}$ on the $5$-MHz detuning grid; A--G mark the allocations (A away from collision lines, B static S2, C single-tone T1, D two-tone M1, E target degeneracy S3,
F low target--control detuning, G static S1). (b) Bare collision lines for both target orderings and the corresponding collision windows extracted from the simulated leakage (shading). (c) $|\theta_{IXX}|$ per $ZX90$ against the conditional rate along the A--F drive rays, with the rate of the nominal 500-ns pulse (dash-dotted line).}
\end{figure*}
\fi
For the leakage measurements in Fig.~\ref{fig:gate_evaluation}(e), we measure the $|0\rangle$, $|1\rangle$, and $|2\rangle$ populations of each qubit after $N \in \{0,$ $1,$ $2,$ $3,$ $4,$ $6,$ $8,$ $12,$ $16,$ $24,$ $32\}$ gates. We weight the eight computational inputs equally and use the heralding procedure of Appendix~\ref{app:experimental_methods}, assignment correction, and $4096$ attempted shots per setting. The full set of sequences is measured twice in the same session. Values in the main text are the means of the two passes, with uncertainties combining the bootstrapped statistical error of the mean and half the difference between the passes.

The leakage population is the $|2\rangle$ population after $N$ gates minus that after a duration-matched idle sequence,
\begin{equation}
P_{\mathrm{L}}(N)=p_2^{\mathrm{gate}}(N)-p_2^{\mathrm{idle}}(N),
\label{eq:leakage_excess_appendix}
\end{equation}
and $P_{\mathrm{any}}$, the probability that any qubit is in $|2\rangle$, follows from the assignment-corrected joint populations of the three qubits. The leaked population after 32 gates quoted in Sec.~\ref{subsec:mixed_leakage} is $P_{\mathrm{any}}$ of the gate sequence minus that of the idle sequence, which itself reaches $1.1\%\pm0.4\%$ after 16.4~$\mu$s and $1.9\%\pm0.4\%$ after 32.8~$\mu$s, the durations of 32 gates of DT-SCR and of sequential CNOT. We fit the leakage population with the leakage--seepage rate model~\cite{wood2018leakage},
\begin{equation}
P_{\mathrm{L}}(N)=\frac{L_1}{L_1+L_2}\left[1-e^{-(L_1+L_2)N}\right],
\label{eq:leak_seep_main}
\end{equation}
where $L_1$ and $L_2$ are the leakage and seepage rates per gate. For each implementation, we jointly fit the control-qubit leakage populations at the ten nonzero depths from both passes, as shown in Fig.~\ref{fig:gate_evaluation}(e). The uncertainties come from a parametric bootstrap over the measured points. Over 20 points each, the $\chi^2$ per degree of freedom is $2.4$ for DT-SCR and $1.2$ for sequential CNOT. Figures~\ref{fig:leakage_diagnostics_appendix}(a) and \ref{fig:leakage_diagnostics_appendix}(b) show the fitted leakage rate per gate and the seepage rate per unit time, $L_2$ divided by the gate duration. The leakage populations of the targets remain below $0.5\%$ at all measured depths for both implementations; Fig.~\ref{fig:leakage_diagnostics_appendix}(c) shows those of all three qubits after 32 gates.
\iflatexml\par
\begin{figure}[t]
\centering
\includegraphics[clip,width=\columnwidth]{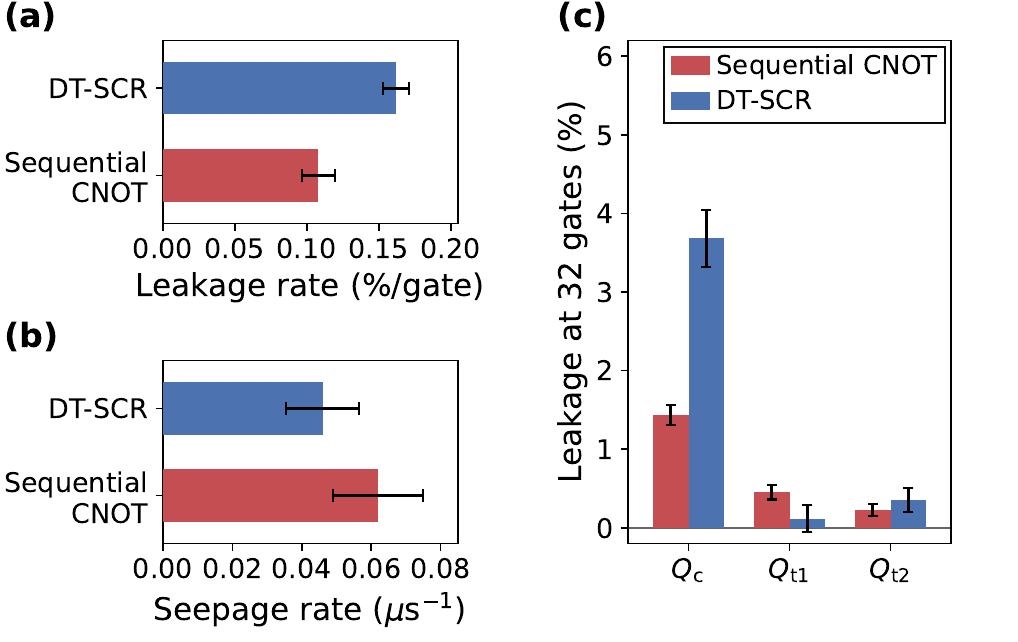}
\caption{\label{fig:leakage_diagnostics_appendix}Leakage--seepage fit results and leakage of each qubit. (a) Fitted leakage rate per gate and (b) seepage rate per unit time. (c) Leakage population of each qubit after 32 gates. Error bars are one standard deviation.}
\end{figure}
\fi

\section{\label{app:collision_maps}\label{app:leakage_analysis}Two-Tone Frequency Collisions}
\subsection{\label{appsub:two_tone_conditions}Two-tone collision conditions}
Besides the interactions of Sec.~\ref{sec:theory}, simultaneous driving changes leakage. Collisions that involve a single tone occur in either implementation and set the usual frequency-allocation constraints of CR gates~\cite{hertzberg2021laser,inoue2026collision,heya2024floquet}. Driving the two tones at once introduces two-tone transitions that open new collision conditions. These new conditions appear at second order in the drive amplitudes, where a process takes one photon from each tone (Sec.~\ref{subsec:mixed_leakage}). Energy conservation then requires a transition frequency to match the sum $\omega_{\mathrm{t}1}+\omega_{\mathrm{t}2}$ or the difference $\omega_{\mathrm{t}1}-\omega_{\mathrm{t}2}$ of the tone frequencies, which a single tone cannot provide. Neither tone needs to be resonant with any transition.

The sum condition excites the control transmon itself. Absorbing one photon from each tone drives the control $0\leftrightarrow2$ or $1\leftrightarrow3$ transition when
\begin{equation}
\Delta_\Sigma\simeq-\alpha_{\mathrm{c}}\quad\text{or}\quad\Delta_\Sigma\simeq-3\alpha_{\mathrm{c}},
\label{eq:main_control_two_photon}
\end{equation}
which are the $\Delta_\Sigma$ poles of Eq.~(\ref{eq:main_ixx_coefficient}). Near these conditions, leakage and the mixed-target interaction grow together, and the perturbative description breaks down. Because transmon anharmonicities are negative, these sum conditions require drive frequencies on average below the control frequency.

Difference conditions, by contrast, transfer an excitation between qubits. Absorbing a photon from one tone and emitting one into the other can move the control excitation to either target and raise it to $|2\rangle$. For target~2, this process leads from $|101\rangle$ to $|002\rangle$ when
\begin{equation}
\omega_{\mathrm{t}2}+\alpha_{\mathrm{t}2}-\omega_{\mathrm{c}}\simeq\omega_{\mathrm{t}1}-\omega_{\mathrm{t}2},
\label{eq:main_mixed_tone_collision}
\end{equation}
where the leading coupling is proportional to $J_2\Omega_1\Omega_2$; exchanging the target labels gives the process into target~1. In architectures where both targets lie above the control, this difference condition can be met whenever the target--target detuning matches the detuning between the target $1\leftrightarrow2$ and the control $0\leftrightarrow1$ transitions, which makes it the main frequency-allocation constraint specific to simultaneous driving. Because these couplings scale as $\Omega_1\Omega_2$, both kinds of two-tone collision matter only near their resonance conditions, which drive-induced level shifts move, as the maps of Fig.~\ref{fig:multitone_map} show. On the triplet of Table~\ref{tab:device}, the mean tone frequency lies more than 700~MHz from the sum conditions of Eq.~(\ref{eq:main_control_two_photon}), and the difference conditions of Eq.~(\ref{eq:main_mixed_tone_collision}) are about 429 and 243~MHz away, so no two-tone collision occurs.

\subsection{\label{appsub:collision_maps}Collision maps}
Figure~\ref{fig:multitone_map} maps the leakage and the mixed-target response of a symmetric model triplet with $\omega_{\mathrm{c}}/2\pi=5$~GHz, $J_1/2\pi=J_2/2\pi=6$~MHz, a ratio $E_{\mathrm{J}}/E_{\mathrm{C}}=50$ of the Josephson and charging energies, which sets the anharmonicities~\cite{koch2007chargeinsensitive}, and both targets $55$--$805$~MHz above the control. We call each pair of target frequencies an allocation. We use $(10,4,4)$ levels without decoherence and unechoed CR pulses with $16$-ns raised-cosine ramps and no cancellation or rotary tones. At each allocation, we solve numerically for the two CR amplitudes at which the $ZXI$ and $ZIX$ rates equal those of a nominal 500-ns CR pulse; the rates match within $1\%$ at $97.1\%$ of the allocations. The dressed endpoint leakage $L_{\mathrm{end}}^{\mathrm{dress}}$ is the endpoint population outside the eight static eigenstates with the largest computational weights, averaged over eight durations from $375$ to $750$~ns. Because it is measured against these eigenstates, it excludes static level mixing.
\iflatexml\par
\begin{figure*}[t]
\centering
\includegraphics[clip,width=\textwidth]{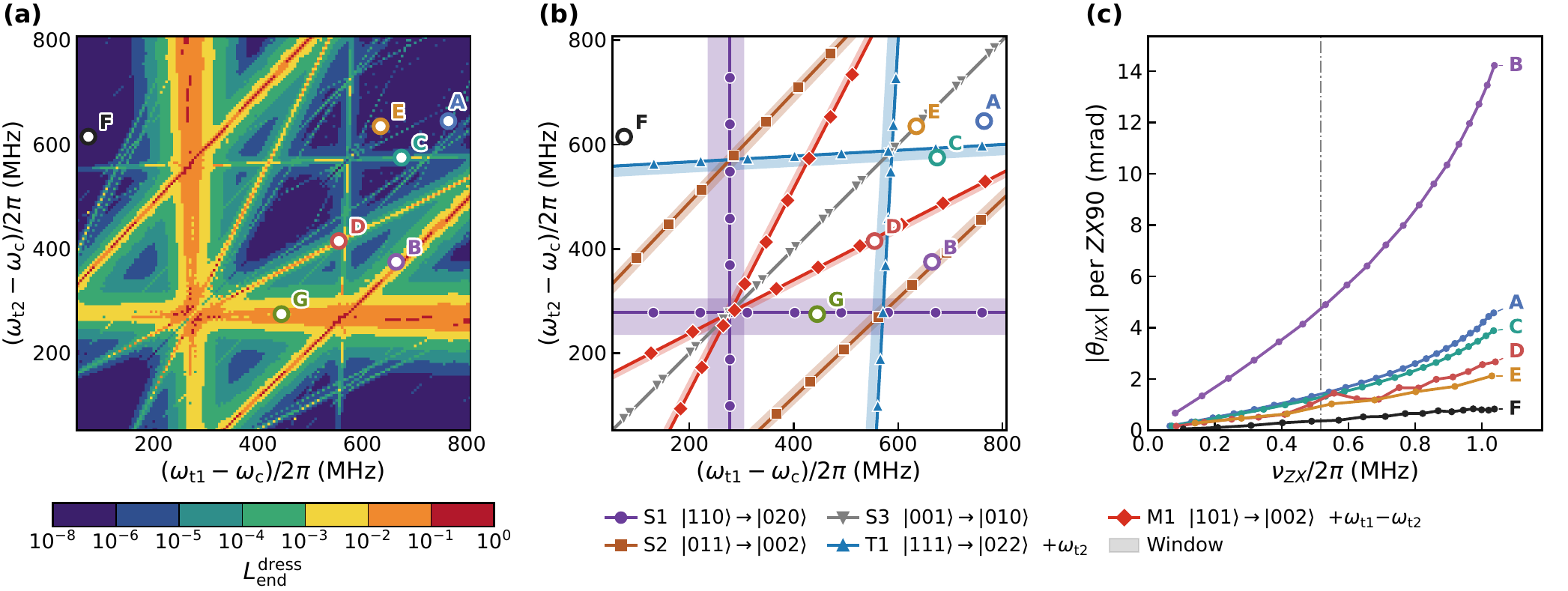}
\caption{\label{fig:multitone_map}Collision landscape of the model triplet (amplitudes for a nominal $500$-ns CR pulse).
(a) Duration-averaged dressed endpoint leakage $L_{\mathrm{end}}^{\mathrm{dress}}$ on the $5$-MHz detuning grid; A--G mark the allocations (A away from collision lines, B static S2, C single-tone T1, D two-tone M1, E target degeneracy S3,
F low target--control detuning, G static S1). (b) Bare collision lines for both target orderings and the corresponding collision windows extracted from the simulated leakage (shading). (c) $|\theta_{IXX}|$ per $ZX90$ against the conditional rate along the A--F drive rays, with the rate of the nominal 500-ns pulse (dash-dotted line).}
\end{figure*}
\fi

The lines of Fig.~\ref{fig:multitone_map}(b) follow the single-tone CR collision analysis~\cite{inoue2026collision} and the static classification~\cite{hertzberg2021laser}. With states ordered as $(\mathrm{c},\mathrm{t}1,\mathrm{t}2)$, S1 ($|110\rangle\to|020\rangle$), S2 ($|011\rangle\to|002\rangle$), and S3 ($|001\rangle\to|010\rangle$) are static, T1 ($|111\rangle\to|022\rangle$ with one photon from tone~2) needs one tone, and M1 ($|101\rangle\to|002\rangle$) is the two-tone transition of Eq.~(\ref{eq:main_mixed_tone_collision}).

To characterize the spread of simulated leakage around these analytical collision lines, we assign each calibrated frequency allocation with $L_{\mathrm{end}}^{\mathrm{dress}}>0.1\%$ to the line corresponding to its most probable leakage pathway. We exclude strongly mixed allocations, for which a dressed computational state has less than $90\%$ weight on its closest bare state. The shaded bands in Fig.~\ref{fig:multitone_map}(b) span the 5th to 95th percentiles of the signed perpendicular distances of the assigned allocations from their respective collision lines.

The fainter features in Fig.~\ref{fig:multitone_map}(a) arise from higher-order transitions, mostly with $L_{\mathrm{end}}^{\mathrm{dress}}<10^{-4}$, and are omitted from Fig.~\ref{fig:multitone_map}(b). Because both targets lie above the control, the scan does not reach the sum conditions. Overall, leakage concentrates near these collision lines and in the strongly mixed bands while remaining low in the far-detuned region. At point D, for example, simultaneous driving produces a leakage peak of $8.5\%$ near $\nu_{ZX}/2\pi=0.49$~MHz, whereas either tone alone yields less than $0.001\%$ at the same drive.

\iflatexml\else\begin{table}[t]
\caption{\label{tab:gate-set}Gate-set benchmark results. Uncertainties for QPT are standard deviations over the three repeats; IRB uncertainties are those of the IRB fits.}
\centering
\footnotesize
\renewcommand{\arraystretch}{1.12}
\setlength{\tabcolsep}{2.5pt}
\begin{tabular}{@{}lllc r@{\,$\pm$\,}l@{}}
\toprule
Gate & Qubits & Method & Duration (ns) & \multicolumn{2}{c}{Fidelity (\%)} \\
\midrule
X90 & Q0 & IRB & 32 & 99.904 & 0.006 \\
X90 & Q1 & IRB & 32 & 99.956 & 0.002 \\
X90 & Q2 & IRB & 32 & 99.967 & 0.004 \\
X90 & Q3 & IRB & 32 & 99.951 & 0.006 \\
X90 & Q4 & IRB & 32 & 99.974 & 0.002 \\
X90 & Q5 & IRB & 32 & 99.967 & 0.003 \\
X90 & Q6 & IRB & 32 & 99.926 & 0.008 \\
\addlinespace
ZX90 & Q3--Q1 & IRB & 512 & 98.452 & 0.173 \\
ZX90 & Q3--Q2 & IRB & 512 & 98.696 & 0.225 \\
ZX90 & Q0--Q1 & IRB & 512 & 98.814 & 0.235 \\
ZX90 & Q0--Q2 & IRB & 512 & 98.056 & 0.417 \\
ZX90 & Q6--Q5 & IRB & 512 & 98.033 & 0.484 \\
ZX90 & Q6--Q4 & IRB & 512 & 98.442 & 0.326 \\
ZX90 & Q3--Q5 & IRB & 512 & 98.755 & 0.236 \\
ZX90 & Q3--Q4 & IRB & 512 & 98.599 & 0.267 \\
\addlinespace
DT-SCR & Q0--Q1,Q2 & QPT & 608 & 92.74 & 0.07 \\
DT-SCR & Q3--Q1,Q2 & QPT & 608 & 95.52 & 0.10 \\
DT-SCR & Q6--Q4,Q5 & QPT & 608 & 93.62 & 0.18 \\
DT-SCR & Q3--Q4,Q5 & QPT & 608 & 92.58 & 0.24 \\
\addlinespace
DT-SCR & Q3--Q1,Q5 & QPT & 512 & 96.58 & 0.07 \\
DT-SCR & Q3--Q2,Q4 & QPT & 512 & 94.52 & 0.58 \\
\bottomrule
\end{tabular}
\end{table}

\fi
Collisions also enlarge the echo-surviving mixed-target interaction. Figure~\ref{fig:multitone_map}(c) follows $|\theta_{IXX}|$, with $\theta_P$ from Eq.~(\ref{eq:mixed_target_angle}), along the drive ray of each allocation, on which both amplitudes are scaled at their calibrated ratio, against the conditional rate $\nu_{ZX}$ of Appendix~\ref{app:hamiltonian}. G is omitted because it coincides with the static S1 collision, where $|110\rangle$ mixes with the noncomputational state $|020\rangle$ and keeps only $57\%$ computational weight. At E, the mixing stays within the computational subspace. At the rate of the nominal 500-ns pulse, $\nu_{ZX}/2\pi=0.517$~MHz, $|\theta_{IXX}|$ at A, C, and F agrees with Eq.~(\ref{eq:main_ixx_coefficient}) evaluated at the calibrated amplitudes within $0.03$~mrad. Near collisions it is larger, by $0.2$~mrad at the two-tone collision D, by a factor of $3$ at the target degeneracy E, and by a factor of $5$ at the static collision B. Along A, $|\theta_{IXX}|$ reaches $2.0$~mrad at $\nu_{ZX}/2\pi=0.68$~MHz (while the leakage stays below $0.006\%$) and $4.6$~mrad at $1.04$~MHz, so the mixed-target interaction is not a leakage effect.

\section{\label{app:cluster}Cluster-State Circuits and Error Budget}
\setcounter{topnumber}{1}
\subsection{\label{appsub:cluster_gates}Gates and circuits}
Table~\ref{tab:gate-set} lists the benchmark fidelities of all gates in the three cluster circuits. We benchmark the single-qubit $X90$ and pairwise $ZX90$ gates by interleaved randomized benchmarking (IRB)~\cite{magesan2012irb}. We benchmark each DT-SCR gate by three-repeat QPT as in Appendix~\ref{app:qpt}, at the duration it has in its circuit, namely 512~ns with DT-SCR on Q3 and 608~ns in the all-DT-SCR circuit. Each circuit consists of its entangling layers between initial and final 32-ns Hadamard layers. During the entangling layers, we apply a staggered $\mathrm{XY4}$ DD sequence~\cite{maudsley1986modified} to idle qubits. For each DT-SCR gate, we choose virtual-$Z$ phases that maximize the mean fidelity of the three-qubit GHZ states it prepares.
\iflatexml\par
\begin{table}[t]
\caption{\label{tab:gate-set}Gate-set benchmark results. Uncertainties for QPT are standard deviations over the three repeats; IRB uncertainties are those of the IRB fits.}
\centering
\footnotesize
\renewcommand{\arraystretch}{1.12}
\setlength{\tabcolsep}{2.5pt}
\begin{tabular}{@{}lllc r@{\,$\pm$\,}l@{}}
\toprule
Gate & Qubits & Method & Duration (ns) & \multicolumn{2}{c}{Fidelity (\%)} \\
\midrule
X90 & Q0 & IRB & 32 & 99.904 & 0.006 \\
X90 & Q1 & IRB & 32 & 99.956 & 0.002 \\
X90 & Q2 & IRB & 32 & 99.967 & 0.004 \\
X90 & Q3 & IRB & 32 & 99.951 & 0.006 \\
X90 & Q4 & IRB & 32 & 99.974 & 0.002 \\
X90 & Q5 & IRB & 32 & 99.967 & 0.003 \\
X90 & Q6 & IRB & 32 & 99.926 & 0.008 \\
\addlinespace
ZX90 & Q3--Q1 & IRB & 512 & 98.452 & 0.173 \\
ZX90 & Q3--Q2 & IRB & 512 & 98.696 & 0.225 \\
ZX90 & Q0--Q1 & IRB & 512 & 98.814 & 0.235 \\
ZX90 & Q0--Q2 & IRB & 512 & 98.056 & 0.417 \\
ZX90 & Q6--Q5 & IRB & 512 & 98.033 & 0.484 \\
ZX90 & Q6--Q4 & IRB & 512 & 98.442 & 0.326 \\
ZX90 & Q3--Q5 & IRB & 512 & 98.755 & 0.236 \\
ZX90 & Q3--Q4 & IRB & 512 & 98.599 & 0.267 \\
\addlinespace
DT-SCR & Q0--Q1,Q2 & QPT & 608 & 92.74 & 0.07 \\
DT-SCR & Q3--Q1,Q2 & QPT & 608 & 95.52 & 0.10 \\
DT-SCR & Q6--Q4,Q5 & QPT & 608 & 93.62 & 0.18 \\
DT-SCR & Q3--Q4,Q5 & QPT & 608 & 92.58 & 0.24 \\
\addlinespace
DT-SCR & Q3--Q1,Q5 & QPT & 512 & 96.58 & 0.07 \\
DT-SCR & Q3--Q2,Q4 & QPT & 512 & 94.52 & 0.58 \\
\bottomrule
\end{tabular}
\end{table}

\fi

\iflatexml\else\begin{figure}[t]
\centering
\includegraphics[clip,width=\columnwidth]{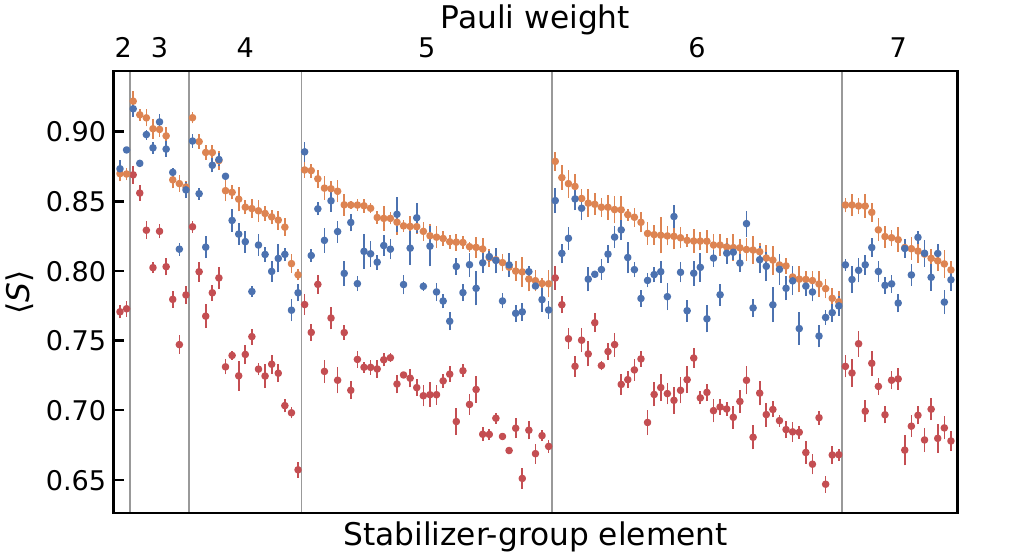}
\caption{\label{fig:cluster_stabilizers}Stabilizer-group expectation values of the seven-qubit cluster state. Measured values of the 127 nonidentity elements, with standard errors over the eight acquisition rounds, for sequential CNOT (red), DT-SCR on Q3 (orange), and all-DT-SCR (blue).}
\end{figure}
\fi
\iflatexml\else\begin{figure}[t]
\centering
\includegraphics[clip,width=\columnwidth]{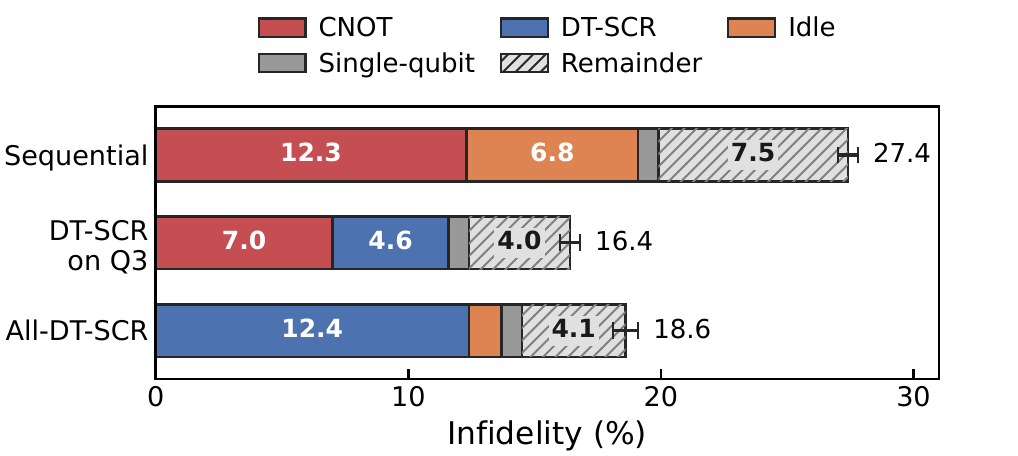}
\caption{\label{fig:cluster_budget}Error budget of the cluster circuits. Contributions to the infidelity $1-F$ of each error source and the remainder for the three circuits. The bar length is the measured infidelity.}
\end{figure}
\fi

\subsection{\label{appsub:cluster_stabilizers}Stabilizer measurement and readout mitigation}
The ideal seven-qubit cluster state $|\psi\rangle$ is uniquely specified by seven commuting stabilizer generators $K_q$, whose $2^7=128$ products $S$ form the stabilizer group and satisfy $|\psi\rangle\langle\psi|=2^{-7}\sum_{S}S$. The generators and state fidelity are
\begin{equation}
K_q = X_q \prod_{r\in\mathcal N(q)} Z_r, \qquad
F = \frac{1}{2^7} \sum_{S} \langle S\rangle,
\label{eq:cluster_stabilizer_fidelity}
\end{equation}
where $\mathcal N(q)$ is the set of neighbors of qubit $q$ in Fig.~\ref{fig:cluster_state}(a). Grouping the 127 nonidentity elements of the stabilizer group by qubit-wise compatibility gives 57 measurement settings. Before the acquisition rounds, we calibrate the output virtual-$Z$ phase of each qubit on the full circuit of each implementation. We rotate the measurement axis of the $X$ qubit of each generator $K_q$ in the $x$--$y$ plane to eight phases and choose the phase that maximizes $\langle K_q\rangle$. To include slow drift of the device in the uncertainties, we measure each circuit in eight acquisition rounds, each running all 57 settings at $10\,000$ attempted shots per setting. Figure~\ref{fig:cluster_stabilizers} shows all 127 measured expectation values, ordered by Pauli weight and within each weight by the value for the circuit with DT-SCR on Q3.
\iflatexml\par
\begin{figure}[t]
\centering
\includegraphics[clip,width=\columnwidth]{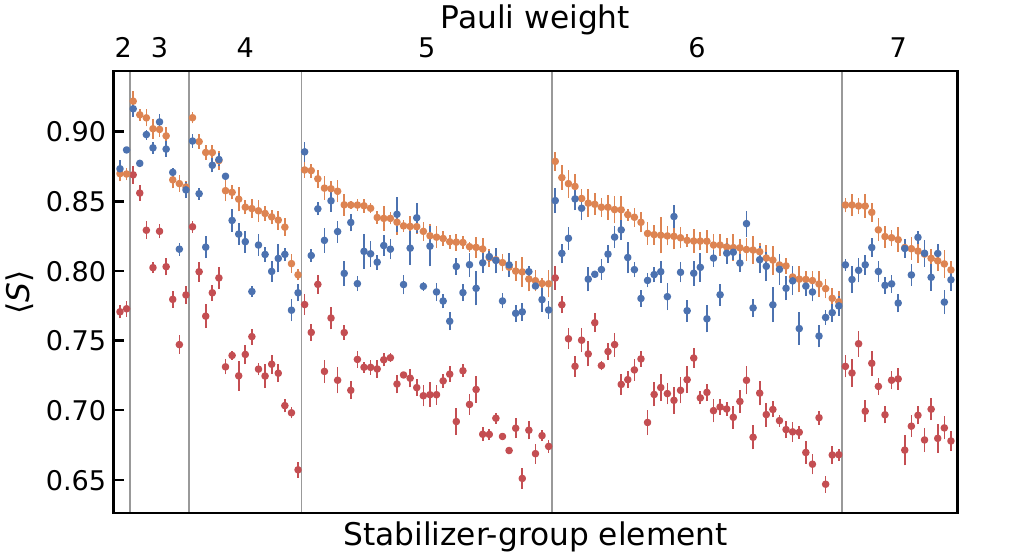}
\caption{\label{fig:cluster_stabilizers}Stabilizer-group expectation values of the seven-qubit cluster state. Measured values of the 127 nonidentity elements, with standard errors over the eight acquisition rounds, for sequential CNOT (red), DT-SCR on Q3 (orange), and all-DT-SCR (blue).}
\end{figure}
\fi

For readout mitigation, we invert the tensor product of the single-qubit assignment matrices of the seven qubits. For each qubit, the error probabilities $\epsilon_0=P(1|0)$ and $\epsilon_1=P(0|1)$ are measured by preparing $|0\rangle$ and $|1\rangle$ before and after each round and averaged. Thermal population and $|1\rangle$-preparation errors inflate the calibrated $\epsilon_1$, so this inversion over-corrects stabilizers involving Q3 and Q6 (yielding expectations above $1$). We therefore keep this inversion and the calibrated $\epsilon_0$ and correct only $\epsilon_1$ of each qubit. Because the $X$ and $Y$ expectation values of each qubit are zero for the ideal state, we set $\epsilon_1-\epsilon_0$ to the bias $P(0)-P(1)$ of its outcomes in the cluster data, averaged over the rounds and over all settings that measure it in the $X$ or $Y$ basis. The fidelities in Sec.~\ref{subsec:cluster_state} use this bias averaged over the three circuits, with uncertainties given by the standard error across the eight rounds. Using the bias of each circuit alone gives 84.8\% for DT-SCR on Q3, 83.1\% for all-DT-SCR, and 70.8\% for sequential CNOT, shifts of 1.2--1.8\% that widen the gap to sequential CNOT. Before mitigation, the respective fidelities are 64.4\% for DT-SCR on Q3, 62.3\% for all-DT-SCR, and 55.5\% for sequential CNOT, all above $50\%$.

\subsection{\label{appsub:cluster_budget}Error budget}
\iflatexml\else\begin{table}[t]
\caption{\label{tab:cluster_coherence}Coherence times of the seven cluster-state qubits, as mean $\pm$ standard deviation over three rounds.}
\centering
\footnotesize
\renewcommand{\arraystretch}{1.12}
\setlength{\tabcolsep}{6pt}
\begin{tabular}{@{}lccc@{}}
\toprule
Qubit & $\omega/2\pi$ (GHz) & $T_1$ ($\mu$s) & $T_2$ ($\mu$s) \\
\midrule
Q0 & 4.196 & $48.6\pm3.3$  & $66.7\pm4.9$ \\
Q1 & 4.793 & $58.2\pm6.4$  & $50.9\pm3.8$ \\
Q2 & 4.726 & $66.7\pm7.9$  & $56.5\pm3.8$ \\
Q3 & 4.148 & $65.0\pm0.3$  & $38.3\pm0.6$ \\
Q4 & 4.557 & $58.5\pm2.0$  & $59.6\pm3.3$ \\
Q5 & 4.663 & $84.6\pm20.9$ & $41.8\pm2.4$ \\
Q6 & 4.194 & $51.0\pm11.5$ & $52.3\pm1.0$ \\
\bottomrule
\end{tabular}
\end{table}

\fi
For the error budget of Sec.~\ref{subsec:cluster_state}, we simulate each circuit with a seven-qubit density matrix. We model each Hadamard gate and each $X90$ target correction of the CNOT and DT-SCR gates as a depolarizing channel with the $X90$ IRB error of Table~\ref{tab:gate-set}, and the $ZX90$ part of each CNOT as one with its IRB error. Because the QPT fidelities include preparation and basis-pulse errors (Appendix~\ref{app:qpt}), we model the error of each DT-SCR gate as the sum of the IRB errors of its two $ZX90$ pairs, minus the control decoherence that this sum counts twice, and scale this error to the gate duration. Idle qubits undergo amplitude and phase damping with the $T_1$ and echo $T_2$ times of Table~\ref{tab:cluster_coherence}. For Q1--Q3, which form the triplet in Table~\ref{tab:device}, the values differ between the two tables because the measurements were taken on different days.
\iflatexml\par
\begin{table}[t]
\caption{\label{tab:cluster_coherence}Coherence times of the seven cluster-state qubits, as mean $\pm$ standard deviation over three rounds.}
\centering
\footnotesize
\renewcommand{\arraystretch}{1.12}
\setlength{\tabcolsep}{6pt}
\begin{tabular}{@{}lccc@{}}
\toprule
Qubit & $\omega/2\pi$ (GHz) & $T_1$ ($\mu$s) & $T_2$ ($\mu$s) \\
\midrule
Q0 & 4.196 & $48.6\pm3.3$  & $66.7\pm4.9$ \\
Q1 & 4.793 & $58.2\pm6.4$  & $50.9\pm3.8$ \\
Q2 & 4.726 & $66.7\pm7.9$  & $56.5\pm3.8$ \\
Q3 & 4.148 & $65.0\pm0.3$  & $38.3\pm0.6$ \\
Q4 & 4.557 & $58.5\pm2.0$  & $59.6\pm3.3$ \\
Q5 & 4.663 & $84.6\pm20.9$ & $41.8\pm2.4$ \\
Q6 & 4.194 & $51.0\pm11.5$ & $52.3\pm1.0$ \\
\bottomrule
\end{tabular}
\end{table}

\fi

The predicted state fidelities are $80.1\%\pm0.8\%$ for sequential CNOT, $87.6\%\pm0.9\%$ for DT-SCR on Q3, and $85.5\%\pm1.1\%$ for all-DT-SCR, with uncertainties from sampling the IRB errors and coherence times. We also add to every DT-SCR gate a coherent $IXX$ rotation by the angle measured on the triplet of Table~\ref{tab:device} (Sec.~\ref{subsec:mixed_leakage}). Equation~(\ref{eq:main_ixx_coefficient}) predicts smaller angles for the other DT-SCR gates. This rotation changes the predictions by less than $0.001\%$. From the excess leakage of DT-SCR, about $0.05\%$ per gate on the same triplet, we estimate that the two or four DT-SCR gates of each circuit add about $0.1$--$0.2\%$ leakage, well below the uncertainties of the predictions. Figure~\ref{fig:cluster_budget} splits the measured infidelity $1-F$ of each circuit into the predicted infidelity, divided among the error sources in proportion to their infidelities when each source is simulated alone, and a remainder. Spread evenly over the entangling layers, the remainder corresponds to a fidelity loss of $2.3$--$2.4\%$ per layer in all three circuits with the pooled readout model. With separate readout models, the loss is $1.4$--$3.0\%$ per layer and largest for the sequential CNOT circuit. Crosstalk between parallel gates is one possible source of the remainder.
\iflatexml\par
\begin{figure}[t]
\centering
\includegraphics[clip,width=\columnwidth]{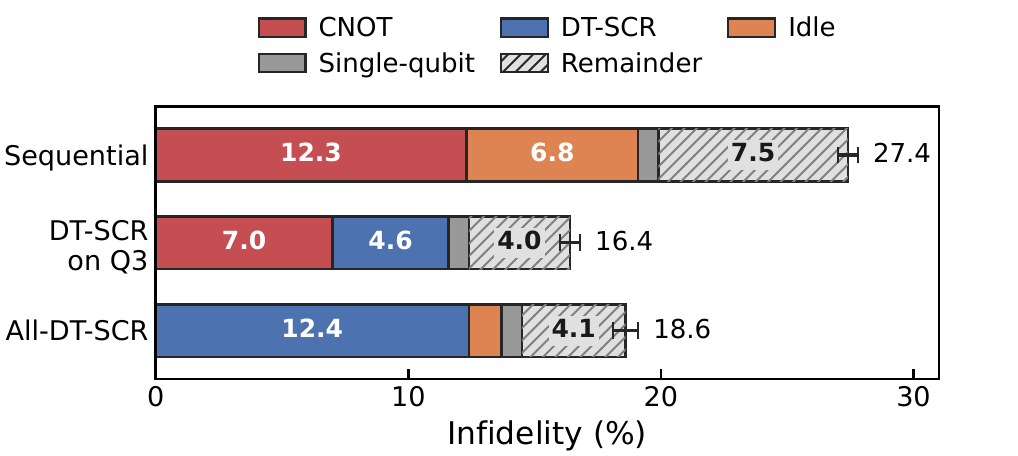}
\caption{\label{fig:cluster_budget}Error budget of the cluster circuits. Contributions to the infidelity $1-F$ of each error source and the remainder for the three circuits. The bar length is the measured infidelity.}
\end{figure}
\fi
\setcounter{topnumber}{2}
\clearpage

\bibliography{refs}
\end{document}